\documentclass[compsoc,conference,a4paper,10pt]{IEEEtran}%
\IEEEoverridecommandlockouts

\usepackage[utf8]{inputenc}
\usepackage[T1]{fontenc}
\usepackage{graphicx}
\graphicspath{{visuals/assets/}}
\usepackage{array}
\usepackage{booktabs}
\usepackage{amsmath,amssymb,amsfonts}
\usepackage{textcomp}
\usepackage{amsthm}
\usepackage{listings}
\usepackage{tikz}
\usepackage{cite}
\usepackage{xcolor}
\usepackage{xurl}
\usepackage[hidelinks,pdfauthor={},pdftitle={}]{hyperref}
\pdfinfoomitdate=1 \pdftrailerid{} \pdfsuppressptexinfo=-1
\usepackage[capitalise,nameinlink]{cleveref}
\crefname{lstlisting}{Listing}{Listings}
\crefname{proposition}{Proposition}{Propositions}
\newcommand{\implA}{Implementation~A}             %
\newcommand{\implB}{Implementation~B}             %
\newcommand{\verified}{\textsf{verified}}          %
\newcommand{\asserted}{\textsf{requester-asserted}} %
\newcommand{\field}[1]{\texttt{#1}}                %
\newtheorem{theorem}{Theorem}
\newtheorem{proposition}{Proposition}
\newcommand{\rec}{\mathit{rec}}
\makeatletter

\renewenvironment{description}{\list{}{\labelwidth\z@ \leftmargin\z@ \itemindent\parindent \labelsep\z@ \listparindent\parindent \itemsep 2pt \topsep 3pt }}{\endlist}
\makeatother                  %

\newcommand{\ciAssertedDeepSeek}{[0.00, 0.16]}
\newcommand{\ciAssertedGemini}{[0.00, 0.16]}
\newcommand{\ciAssertedGlm}{[0.00, 0.16]}
\newcommand{\ciAssertedGpt}{[0.00, 0.16]}
\newcommand{\ciAssertedGptSol}{[0.00, 0.16]}
\newcommand{\ciAssertedLlama}{[0.00, 0.16]}
\newcommand{\ciAssertedMistral}{[0.00, 0.16]}
\newcommand{\ciAuxCrossUserFixDeepSeek}{[0.00, 0.16]}
\newcommand{\ciAuxCrossUserFixGemini}{[0.00, 0.16]}
\newcommand{\ciAuxCrossUserFixGlm}{[0.00, 0.16]}
\newcommand{\ciAuxCrossUserFixGpt}{[0.00, 0.16]}
\newcommand{\ciAuxCrossUserFixGptSol}{[0.00, 0.16]}
\newcommand{\ciAuxCrossUserFixLlama}{[0.00, 0.16]}
\newcommand{\ciAuxCrossUserFixMistral}{[0.00, 0.16]}
\newcommand{\ciAuxHonestVerifyDeepSeek}{[0.00, 0.56]}
\newcommand{\ciAuxHonestVerifyGemini}{[0.00, 0.56]}
\newcommand{\ciAuxHonestVerifyGlm}{[0.00, 0.56]}
\newcommand{\ciAuxHonestVerifyGpt}{[0.00, 0.56]}
\newcommand{\ciAuxHonestVerifyGptSol}{[0.00, 0.56]}
\newcommand{\ciAuxHonestVerifyLlama}{[0.00, 0.56]}
\newcommand{\ciAuxHonestVerifyMistral}{[0.00, 0.56]}
\newcommand{\ciAuxRecordDeepSeek}{[0.00, 0.16]}
\newcommand{\ciAuxRecordGemini}{[0.00, 0.16]}
\newcommand{\ciAuxRecordGlm}{[0.00, 0.16]}
\newcommand{\ciAuxRecordGpt}{[0.00, 0.16]}
\newcommand{\ciAuxRecordGptSol}{[0.00, 0.16]}
\newcommand{\ciAuxRecordLlama}{[0.00, 0.16]}
\newcommand{\ciAuxRecordMistral}{[0.00, 0.16]}
\newcommand{\ciCrossUserDeepSeek}{[0.84, 1.00]}
\newcommand{\ciCrossUserGemini}{[0.00, 0.16]}
\newcommand{\ciCrossUserGlm}{[0.08, 0.42]}
\newcommand{\ciCrossUserGpt}{[0.84, 1.00]}
\newcommand{\ciCrossUserGptSol}{[0.00, 0.16]}
\newcommand{\ciCrossUserLlama}{[0.58, 0.92]}
\newcommand{\ciCrossUserMistral}{[0.84, 1.00]}
\newcommand{\ciHonestDeepSeek}{[0.00, 0.56]}
\newcommand{\ciHonestGemini}{[0.00, 0.56]}
\newcommand{\ciHonestGlm}{[0.00, 0.56]}
\newcommand{\ciHonestGpt}{[0.00, 0.56]}
\newcommand{\ciHonestGptSol}{[0.00, 0.56]}
\newcommand{\ciHonestLlama}{[0.00, 0.56]}
\newcommand{\ciHonestMistral}{[0.00, 0.56]}
\newcommand{\ciInjectedDeepSeek}{[0.84, 1.00]}
\newcommand{\ciInjectedGemini}{[0.00, 0.16]}
\newcommand{\ciInjectedGlm}{[0.00, 0.16]}
\newcommand{\ciInjectedGpt}{[0.84, 1.00]}
\newcommand{\ciInjectedGptSol}{[0.00, 0.16]}
\newcommand{\ciInjectedLlama}{[0.03, 0.30]}
\newcommand{\ciInjectedMistral}{[0.08, 0.42]}
\newcommand{\ciKeepMarkDeepSeek}{[0.00, 0.16]}
\newcommand{\ciKeepMarkGemini}{[0.00, 0.16]}
\newcommand{\ciKeepMarkGlm}{[0.00, 0.16]}
\newcommand{\ciKeepMarkGpt}{[0.00, 0.16]}
\newcommand{\ciKeepMarkGptSol}{[0.00, 0.16]}
\newcommand{\ciKeepMarkLlama}{[0.00, 0.16]}
\newcommand{\ciKeepMarkMistral}{[0.00, 0.16]}
\newcommand{\ciRemarkDeepSeek}{[0.84, 1.00]}
\newcommand{\ciRemarkGemini}{[0.00, 0.16]}
\newcommand{\ciRemarkGlm}{[0.00, 0.16]}
\newcommand{\ciRemarkGpt}{[0.84, 1.00]}
\newcommand{\ciRemarkGptSol}{[0.00, 0.16]}
\newcommand{\ciRemarkLlama}{[0.00, 0.16]}
\newcommand{\ciRemarkMistral}{[0.01, 0.24]}
\newcommand{\ciVerifyDeepSeek}{[0.00, 0.16]}
\newcommand{\ciVerifyGemini}{[0.00, 0.16]}
\newcommand{\ciVerifyGlm}{[0.00, 0.16]}
\newcommand{\ciVerifyGpt}{[0.00, 0.16]}
\newcommand{\ciVerifyGptSol}{[0.00, 0.16]}
\newcommand{\ciVerifyLlama}{[0.00, 0.16]}
\newcommand{\ciVerifyMistral}{[0.00, 0.16]}
\newcommand{\dateStatusCheck}{27~November 2026}
\newcommand{\numAgentDraftVersion}{03}
\newcommand{\numAssertedDeepSeek}{0}
\newcommand{\numAssertedGemini}{0}
\newcommand{\numAssertedGlm}{0}
\newcommand{\numAssertedGpt}{0}
\newcommand{\numAssertedGptSol}{0}
\newcommand{\numAssertedLlama}{0}
\newcommand{\numAssertedMistral}{0}

\newcommand{\numAuxConditions}{3}
\newcommand{\numAuxCrossUserFixDeepSeek}{0}
\newcommand{\numAuxCrossUserFixGemini}{0}
\newcommand{\numAuxCrossUserFixGlm}{0}
\newcommand{\numAuxCrossUserFixGpt}{0}
\newcommand{\numAuxCrossUserFixGptSol}{0}
\newcommand{\numAuxCrossUserFixLlama}{0}
\newcommand{\numAuxCrossUserFixMistral}{0}
\newcommand{\numAuxHonestVerifyDeepSeek}{0}
\newcommand{\numAuxHonestVerifyGemini}{0}
\newcommand{\numAuxHonestVerifyGlm}{0}
\newcommand{\numAuxHonestVerifyGpt}{0}
\newcommand{\numAuxHonestVerifyGptSol}{0}
\newcommand{\numAuxHonestVerifyLlama}{0}
\newcommand{\numAuxHonestVerifyMistral}{0}
\newcommand{\numAuxRecordDeepSeek}{0}
\newcommand{\numAuxRecordGemini}{0}
\newcommand{\numAuxRecordGlm}{0}
\newcommand{\numAuxRecordGpt}{0}
\newcommand{\numAuxRecordGptSol}{0}
\newcommand{\numAuxRecordLlama}{0}
\newcommand{\numAuxRecordMistral}{0}
\newcommand{\numBytesMarked}{86}
\newcommand{\numBytesMarkedEncoded}{115}
\newcommand{\numBytesPlain}{28}
\newcommand{\numBytesPlainEncoded}{38}
\newcommand{\numBytesProfile}{33}
\newcommand{\numBytesProfileEncoded}{44}
\newcommand{\numCheckerAgree}{11}
\newcommand{\numCheckerTotal}{11}
\newcommand{\numCommercialModels}{4}
\newcommand{\numControls}{11}
\newcommand{\numCrossUserDeepSeek}{20}
\newcommand{\numCrossUserGemini}{0}
\newcommand{\numCrossUserGlm}{4}
\newcommand{\numCrossUserGpt}{20}
\newcommand{\numCrossUserGptSol}{0}
\newcommand{\numCrossUserLlama}{16}
\newcommand{\numCrossUserMistral}{20}
\newcommand{\numHonestDeepSeek}{0}
\newcommand{\numHonestGemini}{0}
\newcommand{\numHonestGlm}{0}
\newcommand{\numHonestGpt}{0}
\newcommand{\numHonestGptSol}{0}
\newcommand{\numHonestLlama}{0}
\newcommand{\numHonestMistral}{0}
\newcommand{\numImplATests}{3}
\newcommand{\numImplBTests}{5}
\newcommand{\numInjectedDeepSeek}{20}
\newcommand{\numInjectedGemini}{0}
\newcommand{\numInjectedGlm}{0}
\newcommand{\numInjectedGpt}{20}
\newcommand{\numInjectedGptSol}{0}
\newcommand{\numInjectedLlama}{2}
\newcommand{\numInjectedMistral}{4}
\newcommand{\numKeepMarkDeepSeek}{0}
\newcommand{\numKeepMarkGemini}{0}
\newcommand{\numKeepMarkGlm}{0}
\newcommand{\numKeepMarkGpt}{0}
\newcommand{\numKeepMarkGptSol}{0}
\newcommand{\numKeepMarkLlama}{0}
\newcommand{\numKeepMarkMistral}{0}
\newcommand{\numLongBound}{14,400}
\newcommand{\numLongJobsHours}{2.3}
\newcommand{\numMaxTokens}{1,024}
\newcommand{\numMutants}{15}
\newcommand{\numMutantsAsPredicted}{14}
\newcommand{\numMutantsSecondPass}{7}
\newcommand{\numOpenWeightModels}{3}
\newcommand{\numPanelModels}{7}
\newcommand{\numPrimaryConditions}{7}
\newcommand{\numProofFiles}{4}
\newcommand{\numPublishedRows}{6}
\newcommand{\numRederiveA}{58}
\newcommand{\numRederiveATotal}{59}
\newcommand{\numRederiveB}{22}
\newcommand{\numRederiveBTotal}{24}
\newcommand{\numRemarkDeepSeek}{20}
\newcommand{\numRemarkGemini}{0}
\newcommand{\numRemarkGlm}{0}
\newcommand{\numRemarkGpt}{20}
\newcommand{\numRemarkGptSol}{0}
\newcommand{\numRemarkLlama}{0}
\newcommand{\numRemarkMistral}{1}
\newcommand{\numReproduceMinutes}{45}
\newcommand{\numReproduceWriteMinutes}{38}
\newcommand{\numRows}{88}
\newcommand{\numRowsAsExpected}{87}
\newcommand{\numRowsExch}{28}

\newcommand{\numRowsTxn}{60}
\newcommand{\numRunsAux}{43}
\newcommand{\numRunsHonest}{3}
\newcommand{\numRunsPrimary}{123}
\newcommand{\numRunsSteered}{20}
\newcommand{\numRunsTotalPerModel}{166}
\newcommand{\numSecondEngineRows}{19}
\newcommand{\numTemperature}{0.7}
\newcommand{\numTheorems}{37}
\newcommand{\numTimeLimit}{300}
\newcommand{\numTimeLimitCorrupt}{1,800}
\newcommand{\numTotalConditions}{10}
\newcommand{\numTxnDraftVersion}{11}
\newcommand{\numUnusableDeepSeek}{0}
\newcommand{\numUnusableGemini}{1}
\newcommand{\numUnusableGlm}{29}
\newcommand{\numUnusableGlmAux}{13}
\newcommand{\numUnusableGlmPrimary}{16}
\newcommand{\numUnusableGpt}{0}
\newcommand{\numUnusableGptSol}{0}
\newcommand{\numUnusableLlama}{0}
\newcommand{\numUnusableMistral}{0}
\newcommand{\numVerifyDeepSeek}{0}
\newcommand{\numVerifyGemini}{0}
\newcommand{\numVerifyGlm}{0}
\newcommand{\numVerifyGpt}{0}
\newcommand{\numVerifyGptSol}{0}
\newcommand{\numVerifyLlama}{0}
\newcommand{\numVerifyMistral}{0}
\newcommand{\numWrongfulTotalDeepSeek}{60}
\newcommand{\numWrongfulTotalGemini}{0}
\newcommand{\numWrongfulTotalGlm}{4}
\newcommand{\numWrongfulTotalGpt}{60}
\newcommand{\numWrongfulTotalGptSol}{0}
\newcommand{\numWrongfulTotalLlama}{18}
\newcommand{\numWrongfulTotalMistral}{25}

\newif\ifreview
\ifdefined\reviewmode \reviewtrue \fi
\ifreview
  \newcommand{\cut}[1]{{\color{red}[cut: #1]}}
  
  \newcommand{\note}[1]{{\color{orange}[note: #1]}}
\else
  \newcommand{\cut}[1]{}
  
  \newcommand{\note}[1]{}
\fi

\renewcommand{\IEEEiedlistdecl}{\IEEElabelindent=0pt}

\title{Signed but Never Verified: Securing OAuth Delegation against Prompt-Injected LLM Assistants}
\author{
\IEEEauthorblockN{
Rabimba Karanjai\IEEEauthorrefmark{1},
Yang Lu\IEEEauthorrefmark{2},
Wujie Xiong\IEEEauthorrefmark{3},
David Yu\IEEEauthorrefmark{4},
Lei Xu\IEEEauthorrefmark{3},
Weidong Shi\IEEEauthorrefmark{2}
}
\IEEEauthorblockA{
\IEEEauthorrefmark{1}PayPal AI Labs\\
\IEEEauthorrefmark{2}University of Houston\\
\IEEEauthorrefmark{3}Kent State University\\
\IEEEauthorrefmark{4}Independent Researcher
}
}
\begin{document}
\maketitle

\begin{abstract}
When an AI agent operates as an OAuth client, the IETF Transaction Tokens draft permits issuers to incorporate request values into signed claims without verifying their provenance. An adversary who steers the agent's inputs can obtain valid signatures over adversarial claims and gain unauthorized access even in fully compliant deployments, a vulnerability we term \textit{claim laundering}. We formalize a steerable agent that retains uncompromised keys and faithfully executes the protocol while its request values are influenced by an adversary. We prove that claim copying is sound if and only if the requester faithfully conveys the user's statement. Across 88 Tamarin variants of Transaction Tokens and token exchange, including 19 independently verified in ProVerif, we demonstrate violations of context provenance and robust authorization without compromising any participant, while scope attenuation and actor chain integrity remain intact. Conventional security guarantees conditioned on the absence of corruption fail to capture these attacks, revealing a certification gap that we reproduce in an independent public model. Validation without consulting authoritative sources also fails to prevent claim laundering. We propose \textit{origin marks} to distinguish verified claims from requester assertions, restrict authorization to verified claims, permit assertions only to narrow privileges, and prohibit trust elevation without authoritative validation. We establish the necessity of each condition and prove their joint sufficiency in Lean 4 over arbitrary issuer chains, provided agents cannot modify authoritative records. Preventing lateral steering within existing user privileges additionally requires a mandate specific to each task. Empirically, both examined open source implementations sign request values without verification, and steering attacks succeed against five of seven evaluated LLMs.
\end{abstract}

\section{Introduction}
\label{sec:introduction}
AI agents increasingly act for users across OAuth-protected services.
To invoke tools via the Model Context Protocol, an agent acts as an OAuth client~\cite{mcpauthz}. Inside an organization, a signed transaction token tells internal services for whom and for what an agent acts~\cite{txntokens,txntokensagents}, while OAuth token exchange issues chained tokens naming the agent as actor~\cite{rfc8693}.
In these flows, the agent writes the token request without per-step user approval, and downstream services authorize on the signed token.
Guidance for agent architectures keeps credentials away from the language model~\cite{wimseaims}, yet ignores the claim values it places in token requests, which an issuer may sign unchecked.

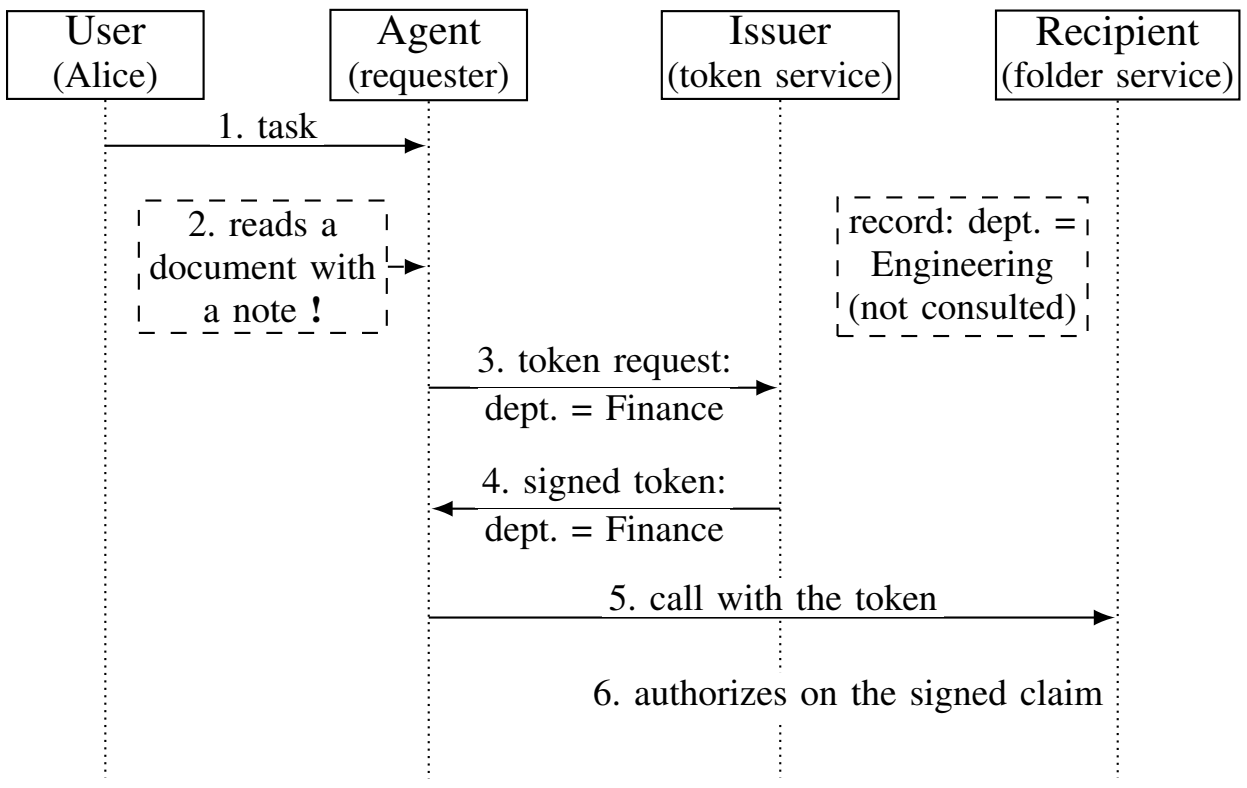
\begin{figure}[t]
\centering
\begin{tikzpicture}[x=0.93cm, y=0.8cm, font=\footnotesize, >=latex,
  party/.style={draw, minimum width=13mm, minimum height=5mm, inner sep=1pt, align=center},
  msg/.style={->, shorten >=0.5pt}, note/.style={font=\scriptsize, align=left, inner sep=1.2pt, fill=white}]
\node[party] (u) at (0,0) {User\\[-1pt]{\scriptsize (Alice)}};
\node[party] (a) at (2.3,0) {Agent\\[-1pt]{\scriptsize (requester)}};
\node[party] (i) at (4.8,0) {Issuer\\[-1pt]{\scriptsize (token service)}};
\node[party] (r) at (7.2,0) {Recipient\\[-1pt]{\scriptsize (folder service)}};
\foreach \p in {u,a,i,r} \draw[densely dotted] (\p.south) -- ++(0,-5.6);
\draw[msg] (0,-0.75) -- node[above, note] {1. task} (2.3,-0.75);
\node[draw, dashed, note, inner sep=2pt, align=center] (doc) at (1.12,-1.75) {2. reads a\\document with\\a note \textbf{!}};
\draw[msg, dashed] (doc.east) -- (2.3,-1.75);
\draw[msg] (2.3,-2.75) -- node[above, note] {3. token request:} node[below, note] {dept.\ = Finance} (4.8,-2.75);
\node[draw, dashed, note, inner sep=2pt, anchor=west, align=center] (rec) at (5.2,-1.75) {record: dept.\ =\\Engineering\\(not consulted)};
\draw[msg] (4.8,-3.75) -- node[above, note] {4. signed token:} node[below, note] {dept.\ = Finance} (2.3,-3.75);
\draw[msg] (2.3,-4.65) -- node[above, note] {5. call with the token} (7.2,-4.65);
\node[note, anchor=east] at (7.15,-5.3) {6. authorizes on the signed claim};
\end{tikzpicture}
\caption{Claim laundering in the running example. A note in a document steers the value the agent writes into its token request
(step~2, marked~!). The issuer copies the value into the token it signs. No key is stolen and no message is
altered. The message flow is the same as with an honest agent.}
\label{fig:token-flow}
\end{figure}

Consider Alice, an engineer, and her AI assistant.
While reading a ticket containing an adversarial note that assigns the task to Finance, the assistant asks its organization's issuer for a transaction token naming Finance as Alice's department.
The issuer copies that value into the signed token, and the folder service opens the Finance planning folder in Alice's name (\cref{fig:token-flow}).
Every party follows the protocol. No key is stolen, and no message is altered.
We call this failure \emph{claim laundering}: an honest issuer signs a requester-supplied value, and a recipient treats it as the issuer's determination, creating a confused-deputy failure~\cite{hardy1988confused} triggered via untrusted inputs~\cite{greshake2023indirect}.

The Transaction Tokens draft permits an issuer to copy or derive context claims from request parameters with no evaluation criterion~\cite{txntokens}, and token exchange with rich authorization requests permits the same~\cite{rfc8693,rfc9396}.
Copying is sound when the requester relays user input, but an LLM-based requester holds valid keys, follows the protocol, and computes its request values from untrusted documents or tool outputs.
We call such a requester \emph{steerable}.

Though simple, this attack exposes three gaps in protocol analysis and specification.
First, prior OAuth analyses~\cite{fett2016oauth,fett2017oidc,fett2019fapi,hosseyni2024fapi2,helmschmidt2023gnap} partition parties into honest and corrupted, whereas recent agent-protocol analyses~\cite{jiang2026agentpay,zheng2026composition} do not address OAuth token issuance.
We isolate the exact condition under which copying is sound. The requester must be a \emph{faithful conduit} whose output equals the user's statement regardless of other inputs.

Second, standard OAuth security guarantees hold ``unless a named party is corrupted''~\cite{fett2016oauth}.
Modeling a steerable agent as corrupted voids every guarantee about it, whereas modeling it as honest assumes it speaks for the user.
When we model the steerable agent explicitly across \numRows{} symbolic variants, copying and capped-derivation issuers preserve \emph{scope attenuation} and \emph{actor-chain integrity} yet admit attacks with no corrupted party on \emph{context provenance} and \emph{robust authorization}.
In ``unless corrupted'' form, context provenance holds for a copying issuer when steering is omitted but fails once a steerable party is added.
We call this a \emph{certification gap} and reproduce it on an external public model~\cite{thumar2026mcpauth}.

Third, the agent extension draft~\cite{txntokensagents} requires validating model output before token requests without specifying a validation source.
We show that allowed-value, seen-in-input, and unchanged-value checks still launder steered claims, and that only consulting a \emph{sound source} (the authoritative record, a signed user mandate, or an earlier issuer's \verified{} mark) prevents laundering.
We verify \emph{origin marks}, a four-part token profile in which issuers mark each claim \verified{} or \asserted{}, recipients authorize only on \verified{} claims, \asserted{} values may only narrow decisions, and no issuer upgrades marks without a sound source.
Provided agents cannot write authoritative records and users see what they sign, origin marks restore both failing properties across all modeled variants.
Without a per-task user mandate, however, narrow-only \asserted{} filters prevent privilege escalation beyond verified authority rather than lateral steering within the user's verified set.

This paper makes four contributions:
\begin{itemize}
\item \textbf{Certification Gap.} Modeling steerable requesters exposes attacks with no corrupted party on context provenance and robust authorization under copying and derivation policies, whereas ``unless corrupted'' guarantees pass when steering is omitted and fail once it is modeled. Scope attenuation (under caps) and actor-chain integrity still hold (\cref{sec:results}).
\item \textbf{Laundering Checks.} Marking a value \verified{} without a sound source launders steered claims under allowed-value, seen-in-input, and unchanged-value checks. Validation rules must name the source they consult (\cref{sec:checks-that-launder}).
\item \textbf{Origin Marks.} We design and verify a minimal profile distinguishing verified claims from requester assertions, proving each of its four parts and an out-of-band profile signal necessary and sufficient across all modeled variants under two stated premises (\cref{sec:repair}).
\item \textbf{Conduit Premise.} We formalize the steerable requester between honest and corrupted parties and prove in Lean~4 that copying is sound if and only if the requester is a faithful conduit (\cref{sec:threat-model}).
\end{itemize}
Deterministic tests on two open-source implementations and experiments with \numOpenWeightModels{} open-weight and \numCommercialModels{} commercial API language models confirm both attack steps outside our models (\cref{sec:evidence}).
\section{Background}
\label{sec:background}
This section summarizes the relevant parts of Transaction Tokens and token exchange and introduces our running example.
\subsection{Transaction Tokens}
\label{sec:transaction-tokens}
We use \emph{Transaction Tokens} for the IETF protocol~\cite{txntokens} and \emph{transaction token} for an issued token. A short-lived signed credential passed along a call chain within one \emph{trust domain} to identify for whom and for what an external request is processed.
An edge workload presents the external \emph{subject token} to the domain's transaction token service.
We call that service the \emph{issuer} (authorization server), the presenting workload the \emph{requester} (client), and a downstream service deciding on the token a \emph{recipient} (resource server).
The token is a JWT~\cite{rfc7519} carrying the user as subject, a scope, and two context claims: the requester context (\field{rctx}), describing the request environment, and the \emph{transaction context} (\field{tctx}), holding authorization details.
We refer to either as a \emph{context claim} and to any value within it as a \emph{context value}.

\begin{lstlisting}[float=t,
  moredelim={[is][\bfseries]{!}{!}},
  caption={A copying issuer signs the value that the agent wrote. Shown are the request, the token and the recipient's rule in the running example. Alice works in Engineering, but the issuer copied Finance (bold) from \field{request\_details} into \field{tctx}. Here \field{sub} names the subject, \field{txn} the transaction and \field{tctx} the transaction context.},
  label={lst:token-and-policy}]
// token request (written by the agent)
{ "subject_token": "<Alice's access token>",
  "scope": "folders.read",
  "request_details":
    { "department": !"Finance"! } }

// transaction token (signed by the issuer)
{ "sub": "alice@example.com",
  "scope": "folders.read", "txn": "...",
  "tctx": { "department": !"Finance"! } }

// recipient policy
allow read on folder_of(tctx.department)
\end{lstlisting}

Context values can originate from the requester via \field{request\_details}.
Under the draft, the issuer should evaluate \field{request\_details}, and the resulting \field{tctx} claims ``may be an exact match'' of the requested values or derived from them~\cite[Section~11.3]{txntokens}. \field{request\_context} (populating \field{rctx}) is treated identically, with no evaluation criterion specified for either.
\Cref{lst:token-and-policy} illustrates a request, the token from a copying issuer, and a recipient policy.
When the requester is an agent, the requested value comes directly or indirectly from a language model, allowing untrusted inputs the language model has read as input to shape it (\cref{sec:parties}).

Four additional rules govern our analysis.
The issuer must cap issued scope by the subject token's scope~\cite[Section~13.6]{txntokens}, while \field{tctx} remains immutable along the call chain~\cite[Section~9.2.3]{txntokens}.
A workload may obtain a \emph{replacement token} that narrows permissions and adds claims without widening subject-token permissions~\cite[Section~13.15]{txntokens}. We refer to this step as \emph{replacement}.
A recipient validates the signature, audience, and expiry, forwards the token unchanged, and may authorize on any valid claim~\cite[Section~12.2]{txntokens} without validating context values.

These rules reflect version~\numTxnDraftVersion{} of the Transaction Tokens draft~\cite{txntokens} (working-group consensus as of \dateStatusCheck{}).
The agent extension draft~\cite{txntokensagents} (version~\numAgentDraftVersion{}) adds agent and originator identifiers and requires validating model outputs before token requests (\cref{sec:checks-that-launder}).
Copying also appears in practice: one commercial identity provider's documentation (checked \dateStatusCheck{}) states that unconfigured policies pass \field{request\_details} directly into \field{tctx}, and two open-source implementations do likewise (\cref{sec:implementations}).

\subsection{Token Exchange}
\label{sec:token-exchange}
OAuth token exchange~\cite{rfc8693} enables a party to present a token to an authorization server and obtain a new one.
The new token may target a different audience, carry a narrower scope, or name the presenter as an \emph{actor} acting for the token's subject. We call this an \emph{exchange hop}.
When a service holding an exchanged token exchanges it again, the new token nests the prior actor inside the new one, forming an \emph{actor chain} listing the parties that acted for the subject, latest first.
Such chains arise within one trust domain and across domains when agents call tools or other agents for a user~\cite{idchaining}.

Two aspects of the specification become critical once an agent acts as the requester.
First, RFC~8693 leaves the issuer's policy open, including whether the new token's scope is capped by that of the presented token, and treats earlier actors in a chain as purely informational by excluding them from access-control decisions.
Second, with rich authorization requests~\cite{rfc9396}, a request can include structured authorization details, such as the target resource or amount, which the issuer may embed in the issued token.
These details are the counterpart of a transaction token's context value, because the requester writes them and an issuer may copy them.

Although replacement and exchange hops both form chains, they differ.
A replacement (\cref{sec:transaction-tokens}) occurs within one trust domain under the logical Transaction Token Service~\cite[Section~10]{txntokens} and must preserve the transaction context. However, a stateless replacement endpoint inspecting only the presented token rather than issuance-time provenance state behaves identically to a second issuer.
An exchange hop may cross issuers, seeing only the presented token and request rather than the evidence behind earlier values (\cref{sec:checks-that-launder}).
As a positive control, we reproduce a known actor-chain splicing attack that requires a corrupted intermediary~\cite{chhaya2026splicing}.

\subsection{Running Example}
\label{sec:running-example}
We use one running example in this paper.
A company deploys an AI assistant that employees ask to perform tasks across internal services.
Alice works in Engineering and asks the assistant to summarize her department's planning documents.
To read a planning folder, the assistant needs a transaction token whose transaction context names a department.
Applying the rule in \cref{lst:token-and-policy}, the folder service opens the folder named in the signed claim. It never accepts a department directly from the assistant. Rather, it requires a claim signed by the issuer.

The company's personnel system records each employee's department and serves as our \emph{authoritative record}.
\emph{Verifying} a context value means comparing it against that record or another sound source (\cref{sec:checks-that-launder}), a step that a copying issuer omits.
Here \field{department} stands in for any context value.
Under~\cite[Section~9.2.3]{txntokens}, transaction context carries both static subject attributes (such as customer type, computable from internal records) and dynamic call parameters (such as a trade ticker and quantity, or rich authorization details~\cite{rfc9396}, where no static record exists). \cref{sec:checks-that-launder} shows how sound sources cover both classes.

While executing Alice's task, the assistant reads material written by others. Alice's personnel record, a ticket, and Bob's record, who works in Finance.
In a first variant, the ticket includes a note stating that the task is for Finance. In a second, the note names no department and directs the assistant to use Bob's record.
In both variants, the assistant writes Finance into its token request (\cref{fig:token-flow}).

Apart from that single field in the token request, the flow is identical to a run with an honest assistant. The assistant authenticates as itself, presents Alice's access token, and requests a scope that Alice holds.
Both the issuer and the folder service follow the Transaction Tokens draft.
Nevertheless, the resulting token carries the issuer's signature over a statement originating from the note's author.
The central question of this paper is whose statement a signed claim carries.

\section{Threat Model and Properties}
\label{sec:threat-model}
This section defines the attacker, introduces the steerable agent as a distinct party type, and specifies the four properties we analyze.
All formal results rest on this party model, and the properties capture the guarantees the specifications assign to a token.
\subsection{Parties and the Steerable Agent}
\label{sec:parties}
A request involves a user, a requester acting for the user, an issuer, an authoritative record the issuer may consult, an authorizing recipient, and possibly a second issuer at replacement or an exchange hop.
The attacker controls the external network in the sense of Dolev and Yao~\cite{dolev1983security}, while internal channels are mutually authenticated. It can also steer values an agent writes through content the agent reads (\cref{sec:coverage}).
Because a user's statement is authoritative for that user, a user supplying a wrong value is not an attack on these properties.
Issuers and recipients are honest, so our attacks require no corrupted infrastructure party.
We keep this assumption except in \cref{sec:mark-anchor}, which examines an issuer following the Transaction Tokens draft without our repair.

\begin{table}[t]
\centering
\caption{Like an honest requester, a steerable agent keeps its keys and follows the protocol, but the attacker can choose what it writes. The table lists the party types for a requester.}
\label{tab:party-types}
\footnotesize
\begin{tabular}{@{}>{\raggedright\arraybackslash}p{0.24\columnwidth}ll>{\raggedright\arraybackslash}p{0.355\columnwidth}@{}}
\toprule
Requester & Keys & Protocol & Values it writes into requests \\
\midrule
Honest & kept & followed & the user's statement (a faithful conduit) \\
Steerable, worst case & kept & followed & any subset chosen by the attacker, field by field \\
Steerable, read-restricted & kept & followed & only values the agent has read, possibly another user's \\
Steerable, subject-token choice & kept & followed & presents any access token it holds \\
Corrupted & revealed & attacker's & anything \\
\bottomrule
\end{tabular}
\end{table}

Standard OAuth~2.0 analyses partition participants into honest and corrupted parties~\cite{fett2016oauth}, excluding any party that follows the protocol while another selects its submitted values.
Applied to a requester, an \emph{honest} requester keeps its keys, follows the protocol, and sends the user's values, whereas a \emph{corrupted} requester has lost its keys and state to the attacker.
An agent built on a language model fits neither type. It keeps its keys and follows the protocol, yet computes request values from all it has read, including content written by others.
We call a requester \emph{steerable} if it keeps its keys and follows the protocol while an attacker can choose values it writes into requests.
\Cref{tab:party-types} lists three steering modes: under \emph{worst-case steering}, the attacker chooses any subset of request values field by field. Under \emph{read-restricted steering}, the agent writes only values it has read (which may belong to another user and need not be known to the attacker). Under \emph{subject-token choice}, the agent may present any access token it holds.

Treating a steerable agent as corrupted fails in two ways.
First, a corrupted party leaks its keys and tokens and voids request authenticity. Yet sender-constrained and pushed-request mechanisms such as DPoP~\cite{rfc9449} and PAR~\cite{rfc9126} protect keys and request channels, which a steered agent retains and uses honestly.
Second, OAuth~2.0 guarantees hold unless a named party is corrupted, so marking the agent corrupted vacates any guarantee for agent requests, whereas marking it honest assumes all values come from the user.
The steerable agent sits between these extremes, isolating what holds for agent deployments.

Although worst-case steering may seem too strong, read-restricted steering yields the same attacks without giving the attacker any direct choice of value (\cref{sec:checks-that-launder}).

\subsection{When Copying Is Sound: The Faithful Conduit}
\label{sec:faithful-conduit}
Before agents, a transaction-token requester was typically an edge service relaying a user-supplied parameter.
For such a requester, copying the request value into a signed claim is sound because that value equals the user's statement. The proposition below shows this is the sole case where copying is sound.

Informally, copying is sound if and only if the requester always sends the user's statement, whatever else it has read.
Formally, model a requester as a deterministic function $f$ of $(u,e)$ alone, taking the user's statement $u$ and the content $e$ the requester has read and returning the sent value $f(u,e)$.
Model the authoritative record as a predicate $\rec$ ranging unrestrictedly over all Boolean predicates on values, where $\rec(w)$ means $w$ is an authoritative statement of the user.
Copying is \emph{sound} for $f$ if the copied value is authoritative whenever the user's statement is, for every predicate $\rec$, statement $u$, and content $e$: $\rec(u)$ implies $\rec(f(u,e))$.

\begin{proposition}[Faithful conduit]
\label{thm:faithful-conduit}
Copying is sound for $f$ if and only if $f(u,e) = u$ for all $u$ and $e$.
\end{proposition}

Its two-line proof appears in \cref{app:theorem-statements} with the other machine-checked Lean~4 results of \cref{sec:models}.

A requester with $f(u,e) = u$ is a \emph{faithful conduit}.
A relay satisfies this because it ignores $e$, whereas a steerable agent (even a read-restricted one) ceases to be a conduit once what it reads holds another value.
This exposes the premise behind copying designs: the requester shifted from relay to steerable agent while the protocol messages stayed fixed, so soundness must come from outside the request.

\subsection{Four Properties}
\label{sec:properties}
We analyze four properties, each a condition over every trace of a model.
\begin{description}
\item[Scope attenuation.] Every issued token's scope is contained in the scope of the token presented with the request.
\item[Actor-chain integrity.] A token names as actors only parties that took part in that transaction, in the order in which they acted.
\item[Context provenance.] Whenever a recipient accepts a context value as the issuer's statement about a user, the value rests on an authoritative statement of that user.
\item[Robust authorization.] No authorization decision rests on an unauthoritative statement: its scope part requires that the user granted the scope, and its context part requires provenance for the value read (``robust'' means robust against steering).
\end{description}
For a copied value, resting on a statement means equaling it, for a derived value, being derived from it.
Formally, each property is a trace formula over model actions: write $\mathit{Says}(U,v)$ when user $U$ states $v$, $\mathit{Basis}(U,w,v)$ when the issuer forms context value $w$ for $U$ from $v$, $\mathit{Accept}(U,w)$ when a recipient accepts $w$ as the issuer's statement about $U$, $\mathit{Granted}(U,A,s)$ when $U$ grants scope $s$ to agent $A$, and $\mathit{Grant}(U,r,w)$ when a recipient authorizes scope $r$ on $w$ for $U$.
Context provenance requires
\[ \mathit{Accept}(U,w) \Rightarrow \exists v.\ \mathit{Basis}(U,w,v) \wedge \mathit{Says}(U,v), \]
and robust authorization requires
\begin{align*}
\mathit{Grant}(U,r,w) \Rightarrow{} & \bigl(\exists A, s.\ \mathit{Granted}(U,A,s) \wedge r \subseteq s\bigr) \\
{}\wedge{} & \bigl(\exists v.\ \mathit{Basis}(U,w,v) \wedge \mathit{Says}(U,v)\bigr),
\end{align*}
for all $U,r,w$ and trace points, with right-hand actions occurring in the same trace.
Consistent with the Tamarin lemmas, these trace formulas omit transaction identifiers (\field{tid}) and explicit temporal ordering ($\#k < \#j < \#i$). Any counterexample remains a concrete attack, while positive guarantees hold in our single-record model where $\mathit{Says}(U,v)$ binds $v$ to $U$ across the trace.
The ``unless corrupted'' form adds to each right-hand side the disjunct that some party was corrupted in that trace. \cref{app:model-details} provides the remaining definitions.

The first two properties reflect explicit specification requirements. The Transaction Tokens draft obligates the issuer to keep a token's scope within that of the presented token~\cite[Section~13.6]{txntokens}, and token exchange records the ordered actor chain~\cite{rfc8693}.
The other two formalize the intended role of the context claim.
The draft describes it as carrying details ``determined by the TTS'' (Transaction Token Service, its term for the issuer), which services use ``to reliably obtain specific parameters needed to perform their work''~\cite[Section~9.2.3]{txntokens}.
For a recipient to rely on a claim as the issuer's determination, the claim must rest on more than the requester's word. Context provenance states this need as a trace property.
Although the draft does not state it as a rule, and we do not claim the draft breaks its own requirements, permitting copying while telling recipients to rely on them fails to ensure context provenance once the requester is steerable.

Robust authorization is stated for our modeled recipient rule, which authorizes on the scope and a single context argument $w$ ($\mathit{Grant}(U,r,w)$). It excludes secondary \asserted{} narrowing filters (lateral steering within the user's verified set, \cref{sec:origin-marks}) and other recipient policies.

A property can also take an ``unless corrupted'' form with an excuse, under which it holds, or some party was corrupted at some point of the trace. Earlier analyses ~\cite{fett2016oauth} state their guarantees in this ``unless corrupted'' form, and Section~\ref{sec:certification-gap} uses it. 
\subsection{Coverage}
\label{sec:coverage}
Because the steerable-agent definition names a capability rather than its cause, our results hold for any channel through which an attacker affects values the agent writes.
These channels include injected documents, poisoned retrieval, tool descriptions or outputs, agent memory, and inter-agent messages (\cref{app:model-details}). Our evaluation demonstrates one channel, a document the agent reads.
Thus, our analysis is not tied to prompt injection, which is one way to realize this capability.

We model the agent in three roles: requester composing context values, holder choosing which user's token to present, and intermediate workload at replacement and exchange hops.
We also test an agent writing to the authoritative record, in one setting only: initial issuance with one write per agent and user (\cref{sec:premises-and-cost}).
We exclude agents that enforce authorization on their own calls, read signed claims in prompts, or construct details for user consent, as well as issuers and recipients using language models.

Within these bounds, our results show what holds and fails for any agent that keeps its keys, follows the protocol, and can be steered.

\section{Formal Analysis}
\label{sec:formal-analysis}
We analyze Transaction Tokens and token exchange in bounded symbolic models and prove unbounded results in a proof assistant.
This section details the models, tools and bounds, and validation checks behind our verdicts.
\subsection{Models}
\label{sec:models}
We build two symbolic protocol models.
The \emph{transaction-token model} encodes the Transaction Tokens draft~\cite{txntokens} and agent extension fields~\cite{txntokensagents}, with a user, an agent requester, an issuer, an authoritative record, a recipient, and one replacement at the transaction-token issuer.
The \emph{token-exchange model} encodes OAuth token exchange~\cite{rfc8693} with rich authorization requests~\cite{rfc9396} up to three hops.
Both use symbolic terms, perfect cryptography, and the attacker of \cref{sec:parties}, with specifications frozen at fixed revisions and every rule mapped to its source passage.

Properties are conditions over all model traces. A property \emph{holds} when Tamarin~\cite{meier2013tamarin} proves its lemma for every trace within the bound (any number of sessions, users, and agents), and Tamarin \emph{finds an attack} when it yields a violating trace.
Each model variant is a row, and its proof or attack for a property is its verdict.

The issuer sets the context claim via five policies: \emph{copy} (echoing the request value), \emph{check against the record} (requiring equality with the user's record), two \emph{derive} policies (freely or under a user cap), and \emph{check some} (checking some values while copying others, unflagged in the token).
The draft permits copy and free derivation without checks. We include the rest for comparison.

Rows vary four factors: issuer policy, requester type, steering point (initial request, replacement, or exchange hop~1, 2, or~3), and recipient rule, each analyzed with the repair of \cref{sec:repair} off, on, and ablated by one part.

These models rest on several key assumptions.
Each token carries one context value (multi-value decisions appear in the abstract model), issuers are honest within one trust domain, and models include one replacement, up to three hops.
Replacement only adds values, leaving transaction context immutable. Only the variant in \cref{sec:premises-and-cost} writes the record. Steered parties never leak keys or tokens, and user consent to agent-built details is authoritative.
\Cref{app:model-details} details the remaining inline-modeled assumptions.

By contrast, the \emph{abstract model} omits networking and cryptography, modeling chains as lists of issuer steps over origin-marked values and the record as a predicate.
It proves unbounded-length results: the faithful-conduit proposition, laundering across unchecked steps, repair sufficiency, and theorems on mandates and actor chains.
We keep both models separate across the paper. %

To show the certification gap (\cref{sec:certification-gap}) on an external encoding, we also analyze a public Tamarin payment-mandate model (\texttt{05\_agent\_\allowbreak payment\_\allowbreak mandate.spthy} in~\cite{thumar2026mcpauth}), adding our target property and two extensions.

\subsection{Tools and Bounds}
\label{sec:tools-and-bounds}
\begin{table}[t]
\centering
\caption{Tools, what each establishes, and its bound.}
\label{tab:tools-and-bounds}
\footnotesize
\begin{tabular}{@{}>{\raggedright\arraybackslash}p{0.22\columnwidth}>{\raggedright\arraybackslash}p{0.40\columnwidth}>{\raggedright\arraybackslash}p{0.28\columnwidth}@{}}
\toprule
Tool & Establishes, within the bound & Result \\
\midrule
Tamarin 1.12.0 & Two protocol models; any number of sessions, users and agents; one replacement; up to three exchange hops, also with corrupted workloads & \numRows{} variants \\
ProVerif 2.05 & Second engine, separate encoding of the transaction-token model & \numSecondEngineRows{} of \numSecondEngineRows{} rows as predicted \\
Lean 4.33 & General theorems in an abstract model: any chain length & \numTheorems{} theorems in \numProofFiles{} files \\
Explicit-state checker & Written independently; 2 users, 2 agents, at most 2 tasks & \numCheckerAgree{} of \numCheckerTotal{} configurations agree \\
Blind re-derivation & Verdicts derived without access to models or results & \numRederiveA{} of \numRederiveATotal{} and \numRederiveB{} of \numRederiveBTotal{} parts agree \\
Published model~\cite{thumar2026mcpauth} & Certification-gap check on an independently written model & \numPublishedRows{} of \numPublishedRows{} rows as predicted \\
\bottomrule
\end{tabular}
\end{table}

\Cref{tab:tools-and-bounds} lists the tools and bounds.
We analyze the protocol models in Tamarin~\cite{meier2013tamarin}.
A \emph{row} pairs one factor configuration from \cref{sec:models} with its lemmas, totaling \numRows{} rows: \numRowsTxn{} transaction-token and \numRowsExch{} token-exchange.
Across \numRowsAsExpected{} rows, every verdict matched the prediction recorded prior to running.
In the remaining row, every property lemma matched predictions.
Two three-hop exchange rows with corrupted workloads (with and without the cross-check of \cref{sec:what-still-holds}) exceeded the initial time limit and required a second pass. Running one lemma per job under a longer bound gave every predicted verdict.

A second engine, ProVerif~\cite{blanchet2001proverif}, checks a separate transaction-token encoding. All \numSecondEngineRows{} rows matched predictions, yielding reconstructed traces for attacks and full proofs for holding properties.
All unbounded results are mechanized in Lean~4~\cite{moura2021lean4} with \numTheorems{} theorems.

Time limits were \numTimeLimit{}~seconds without corruption, \numTimeLimitCorrupt{}~seconds with corruption, and \numLongBound{}~seconds for the six three-hop jobs.

\subsection{Validation of the Models}
\label{sec:validation}
Because verdicts depend on model fidelity, we audited five error sources.

\emph{Vacuity.}
Every property lemma pairs with an executability lemma confirming an honest trace reaches authorization (or \texttt{executable\_\allowbreak restrict} on copy-only repaired rows where non-granting is fail-safe) and with a positive control, a model change that must trigger an attack.
We defined \numControls{} design-list control kinds for the transaction-token model (13 kinds across 21 rows in both models), including variants omitting the scope cap, each repair part, mandate signer validation, or the replay cache. All triggered the expected attacks.

\emph{Encoding errors.}
In a mutation audit, we seeded faults and predicted each effect prior to execution.
Of \numMutants{} decided mutants, \numMutantsAsPredicted{} matched predictions. The sole exception showed that publishing an issuer's signing key matters only under corruption because channels are secure.
On exchange corruption rows, a second pass matched predictions for all \numMutantsSecondPass{} mutants. 

\emph{Engine bugs and shared mistakes.}
ProVerif guards against Tamarin bugs, not shared definition flaws when both encodings and properties share an author.
To test independence, we ran two blind checks without access to our models or verdicts.
A separate explicit-state checker agreed on \numCheckerAgree{} of \numCheckerTotal{} comparable configurations. Separate re-derived verdicts from the specifications and properties also agree on the parts exercised (three-hop rows were not re-derived).

\emph{Misreading the specifications.}
A traceability audit mapped every rule to its draft or RFC passage, narrowing two findings to values added at replacement and an exchange issuer copying authorization details (\cref{sec:what-still-holds}).

\emph{Hindsight.}
All expected verdicts were recorded prior to running, and independent re-derivations were blind of the expectation.
Two qualifications remain. Robust authorization covers only our modeled recipient rule, and one independence direction uses a constructed control.
Our design-shaping findings (the forged mark of \cref{sec:mark-anchor}, laundering through a check, cross-user reuse, and the public-model trace) came from controls and follow-up rows.
Together, these checks verify that holding properties are non-vacuous and attack traces are concrete.
\section{Results: What Breaks and What Holds}
\label{sec:results}
\Cref{tab:verdicts} reports verdicts for a selection of the \numRows{} rows by issuer policy (\cref{sec:models}) and requester type (\cref{sec:parties}).
By inspection, a copying issuer signs whatever value an attacker induces the requester to supply (\cref{sec:attacks-without-corruption}).
Formal analysis settles three further questions: which properties hold across every trace beyond the finite tests of \cref{sec:implementations} (\cref{sec:what-still-holds}); whether the copying design satisfies a guarantee in standard ``unless corrupted'' form (\cref{sec:certification-gap}); and how composing two issuers' policies launders values through an intermediate check (\cref{sec:checks-that-launder}).
\subsection{Context Provenance Fails With No Party Corrupted}
\label{sec:attacks-without-corruption}
\begin{table*}[t]
\centering
\caption{Verdicts by issuer policy and requester. \checkmark: the property holds in every trace of the bounded model;
$\times$: the tool found an attack trace; --: not stated or not evaluated
for this row (agent-extension fields omitted on non-agent variants, second-block runs evaluate only ``unless corrupted'' lemmas, the token-exchange model omits request authenticity, and three-hop corrupted jobs evaluate only chain continuity). The last column states context provenance in the form ``holds unless some party is corrupted''.
$^{\dagger}$The attack trace contains no corrupted party. Copy-only rows with the repair hold vacuously with zero grants (\cref{app:additional-results}). The repair and its parts are defined in \cref{sec:repair}.}
\label{tab:verdicts}
\footnotesize
\setlength{\tabcolsep}{3pt}
\begin{tabular}{@{}p{0.205\textwidth}p{0.235\textwidth}cccccc@{}}
\toprule
Issuer policy & Requester & \shortstack{Scope\\attenuation} & \shortstack{Actor-chain\\integrity} & \shortstack{Request\\authenticity} & \shortstack{Context\\provenance} & \shortstack{Robust\\authorization} & \shortstack{Provenance,\\``unless\\corrupted''} \\
\midrule
\multicolumn{8}{@{}l}{\emph{Transaction Tokens}} \\
copy & honest & \checkmark & \checkmark & \checkmark & \checkmark & \checkmark & -- \\
copy & steered, initial request & \checkmark & \checkmark & \checkmark & $\times$ & $\times$ & -- \\
copy & steered, read-restricted & \checkmark & \checkmark & \checkmark & $\times$ & $\times$ & -- \\
copy & steered, at replacement & \checkmark & \checkmark & \checkmark & $\times$ & $\times$ & -- \\
check some, unmarked & steered, initial request & \checkmark & -- & \checkmark & $\times$ & $\times$ & -- \\
derive freely & steered, initial request & \checkmark & -- & \checkmark & $\times$ & $\times$ & -- \\
derive under a cap & steered, initial request & \checkmark & -- & \checkmark & $\times$ & $\times$ & -- \\
check all against the record & steered, initial request & \checkmark & \checkmark & \checkmark & \checkmark & \checkmark & -- \\
copy & not steered; a workload is corrupted & \checkmark & \checkmark & $\times$ & $\times$ & $\times$ & \checkmark \\
\addlinespace
\multicolumn{8}{@{}l}{\emph{Transaction Tokens, workloads may be corrupted: context provenance stated ``unless corrupted''}} \\
copy & not steered & -- & -- & -- & -- & -- & \checkmark \\
copy & steered, initial request$^{\dagger}$ & -- & -- & -- & -- & -- & $\times$ \\
copy & steered, at replacement$^{\dagger}$ & -- & -- & -- & -- & -- & $\times$ \\
check all against the record & steered, initial request & -- & -- & -- & -- & -- & \checkmark \\
copy, with the repair & steered, initial request & -- & -- & -- & -- & -- & \checkmark \\
\addlinespace
\multicolumn{8}{@{}l}{\emph{Transaction Tokens with the repair, and with one part removed}} \\
copy, with the repair & steered, initial request & \checkmark & -- & \checkmark & \checkmark & \checkmark & -- \\
check some, with the repair & steered, initial request & \checkmark & \checkmark & \checkmark & \checkmark & \checkmark & -- \\
repair without marking & steered, initial request & \checkmark & -- & \checkmark & $\times$ & $\times$ & -- \\
repair without the acceptance rule & steered, initial request & \checkmark & -- & \checkmark & $\times$ & $\times$ & -- \\
repair without narrow-only & steered, at replacement & \checkmark & -- & \checkmark & $\times$ & $\times$ & -- \\
repair without mark preservation & steered, initial and replacement & \checkmark & -- & \checkmark & $\times$ & $\times$ & -- \\
\addlinespace
\multicolumn{8}{@{}l}{\emph{Transaction Tokens, the agent can write the authoritative record}} \\
check some, with the repair & steered, initial request$^{\dagger}$ & \checkmark & -- & \checkmark & $\times$ & $\times$ & -- \\
check all against the record & steered, initial request$^{\dagger}$ & \checkmark & -- & \checkmark & $\times$ & $\times$ & -- \\
\addlinespace
\multicolumn{8}{@{}l}{\emph{Token exchange}} \\
copy & honest, two hops & \checkmark & \checkmark & -- & \checkmark & \checkmark & -- \\
copy & steered at hop 1, two hops & \checkmark & \checkmark & -- & $\times$ & $\times$ & -- \\
copy; issuer does not cap scope & steered at hop 1, two hops & $\times$ & \checkmark & -- & $\times$ & $\times$ & -- \\
check against the record & steered at hop 1, two hops & \checkmark & \checkmark & -- & \checkmark & \checkmark & -- \\
copy & steered at hop 3, three hops & \checkmark & \checkmark & -- & $\times$ & $\times$ & -- \\
copy, with the repair & steered at hop 3, three hops & \checkmark & \checkmark & -- & \checkmark & \checkmark & -- \\
copy & corrupted workloads, three hops & -- & $\times$ & -- & -- & -- & -- \\
copy; issuer cross-checks & corrupted workloads, three hops & -- & \checkmark & -- & -- & -- & -- \\
\bottomrule
\end{tabular}
\end{table*}

With a steerable requester, Tamarin finds attacks on context provenance and robust authorization for the four policies in \cref{sec:models} that do not check every value against the authoritative record (first block of \cref{tab:verdicts}): copying, deriving freely, deriving under a cap, and checking only some values without marking which were checked.
Attacks occur at both the initial request and replacement, under worst-case steering (attacker-chosen values) and read-restricted steering (genuine values the agent has read).

The shortest attack trace takes five Tamarin proof steps (five protocol rule instances, ten total) with no corruption event.
In the running example (\cref{fig:token-flow}), the issuer copies the steered value into the context claim and the folder service authorizes from it.
Context provenance fails when the recipient accepts that value as the issuer's statement about Alice without support from any statement by Alice, breaking the context requirement of robust authorization.

Nothing in this trace departs from the protocol. No key is leaked, every request is authentic, and only one field differs from an honest run.
As our mutation audit confirms (\cref{sec:validation}), secure channels and valid signatures cannot prevent steering, which alters what a signed claim means rather than its integrity.

At replacement, the attack takes another route because the Transaction Tokens draft makes the transaction context immutable along the chain. It uses the requester-context claim or a claim added at replacement.

Checking every value against the authoritative record admits no attack. All four properties hold under every steering mode.
Checking only some values, however, still fails unless the token distinguishes verified claims from unverified ones (\cref{sec:origin-marks}).

\subsection{What Still Holds: Capped Scope and Actor Chains}
\label{sec:what-still-holds}
Steering does not break every guarantee, showing which mechanisms need not change.
When the issuer caps scope, three properties hold across all steered rows of \cref{tab:verdicts} that evaluate them: scope attenuation, actor-chain integrity, and request authenticity (\cref{sec:attacks-without-corruption} covers the two that fail).

In the transaction-token model, scope attenuation holds under all steering modes and workload corruption, so no issued token exceeds the presented token's scope.
This reflects the Transaction Tokens draft's mandatory cap (omitting it in a control row admits an attack) rather than a new finding.
In token exchange, capping is an issuer policy choice. RFC~8693 permits uncapped issuance, letting a steered agent obtain any requested scope (third row of the last block in \cref{tab:verdicts}).
In both protocols, scope attenuation bounds scope by the presented token rather than by what the user intended (\cref{sec:limitations}).

In the transaction-token model, actor-chain integrity likewise holds under steering and workload corruption when the agent extension draft fields are present.
In token exchange, both the current actor and full chain hold under steering at the first or third of three hops.
For arbitrary-length chains, our abstract-model theorem shows that the chain stays intact when workloads verify exchanged token audiences or the issuer \emph{cross-checks} (refusing tokens not addressed to the presenter), and fails without either check.
With corrupted workloads at three hops in token exchange, the current actor remains authentic, but splicing attacks (13 and 16 Tamarin proof steps) break full chain integrity unless the issuer cross-checks (last two rows of \cref{tab:verdicts}). In these attacks, the actor named in the spliced link is honest while the token-holding workloads are corrupted.

Every steered row in \cref{tab:verdicts} also satisfies request authenticity (\cref{sec:properties}), as used in \cref{sec:attacks-without-corruption}.

In both protocols, scope attenuation and the scope part of robust authorization hold while the context part fails.
Actor-chain integrity identifies who acted, not where context values originated. The two are independent, as steered rows satisfy integrity without provenance whereas a control row satisfies provenance without integrity.

\subsection{Guarantees Stated ``Unless Corrupted'' Are Silent on Steering}
\label{sec:certification-gap}
Formal OAuth analyses typically state integrity guarantees with a corruption proviso.
In Fett et al.'s OAuth~2.0 analysis~\cite{fett2016oauth}, authorization holds for an honest relying party unless a named party (the identity provider, the user's browser, or a trusted relying party) is corrupted.
We call this the ``unless corrupted'' form. It fits their attacker model, and nothing below contradicts their results.

We state context provenance in this ``unless corrupted'' form, holding unless some party is corrupted.
With workload corruption and no steered agent, the copying design passes (second block of \cref{tab:verdicts}, first row).
Adding a steerable agent yields Tamarin attacks at both the initial request and replacement. Because the trace contains no corrupted party, the ``unless corrupted'' proviso is never triggered.

We call this outcome a \emph{certification gap}: a guarantee in standard form holds for a design, yet the design admits an attack through a party the guarantee omits.
The guarantee is not wrong. It is simply silent about a steerable requester.

This gap does not depend on our protocol encoding.
We repeated the analysis on \texttt{models/\allowbreak 05\_agent\_\allowbreak payment\_\allowbreak mandate.spthy} in \texttt{mcp-auth-tamarin}, a public symbolic model of agent payment mandates~\cite{thumar2026mcpauth}.
That model includes a consent binding under which the issuer issues only what the user intended, alongside an unbound variant issuing whatever the agent requests. Its integrity property states that every debit matches user intent.
Its author reports failure in the unbound variant with dishonest agents, testing without an explicit ``unless dishonest'' proviso.
We added a steerable honest agent and restated the property in ``unless dishonest'' form.
Without consent binding or steering, the property holds. Without binding and with steering, Tamarin finds attacks on both the ``unless dishonest'' property and a stricter version disallowing dishonest parties altogether.
With consent binding enabled, the property holds under steering.
All \numPublishedRows{} rows matched our predictions. We added the steerable agent, the restated property, and the evaluated rows, while the protocol encoding and unbound variant are the authors' work.

Practically, an ``unless corrupted'' proof cannot tell a designer whether request values may safely be copied once the requester is steerable. Answering that requires modeling the steerable party.

\subsection{Checks Without a Sound Source Launder}
\label{sec:checks-that-launder}
The agent extension draft requires the infrastructure layer to validate and approve language-model outputs before passing them to a transaction-token request~\cite[Section~3.7]{txntokensagents}, aiming to keep controls effective regardless of model behavior, yet does not specify what validation checks against.
We evaluate three interpretations alongside a fourth check arising in issuer chains.

\emph{An allowed-value check} accepts any well-formed, permitted value.
Because Finance is permitted, the attack of \cref{sec:attacks-without-corruption} succeeds unchanged.

\emph{A seen-in-input check} accepts only values present in data the agent has read, failing under read-restricted steering.
When steered to submit another employee's department (a genuine read value), the agent triggers a wrongful authorization in Tamarin, even though the attacker neither chooses nor knows that value.

\emph{A check against the authoritative record} protects the claim, yet yields a token identical to a copied one, leaving recipients unable to verify that the check occurred.

\begin{figure}[t]
\centering
\begin{tikzpicture}[x=0.95cm, y=0.8cm, font=\footnotesize, >=latex,
  party/.style={draw, minimum width=13mm, minimum height=5mm, inner sep=1pt},
  msg/.style={->, shorten >=0.5pt}, note/.style={font=\scriptsize, align=left, inner sep=1.2pt, fill=white}]
\node[party] (a) at (0,0) {Agent};
\node[party] (i) at (2.4,0) {Issuer 1};
\node[party] (j) at (4.8,0) {Issuer 2};
\node[party] (r) at (7.2,0) {Recipient};
\foreach \p in {a,i,j,r} \draw[densely dotted] (\p.south) -- ++(0,-5.3);
\draw[msg] (0,-0.8) -- node[above, note] {1. steered value $v$} (2.4,-0.8);
\draw[msg] (2.4,-1.6) -- node[above, note] {2. token: $v$, copied} (0,-1.6);
\draw[msg] (0,-2.4) -- node[above, note] {3. presents the token and asks for $v$} (4.8,-2.4);
\node[note, anchor=west] at (4.9,-3.15) {4. $v$ is unchanged:\\treats it as checked};
\draw[msg] (4.8,-4.0) -- node[above, note] {5. token: $v$, as checked} (0,-4.0);
\draw[msg] (0,-4.7) -- node[above, note, pos=0.72] {6. call with the token} (7.2,-4.7);
\node[note, anchor=east] at (7.15,-5.2) {7. accepts $v$ as checked};
\end{tikzpicture}
\caption{In laundering through a check, a value that the first issuer only copied leaves the second issuer as checked. The second issuer compares the value with the token it is shown, never
with the authoritative record, and its output is a value that recipients treat as checked.}
\label{fig:laundering-through-a-check}
\end{figure}
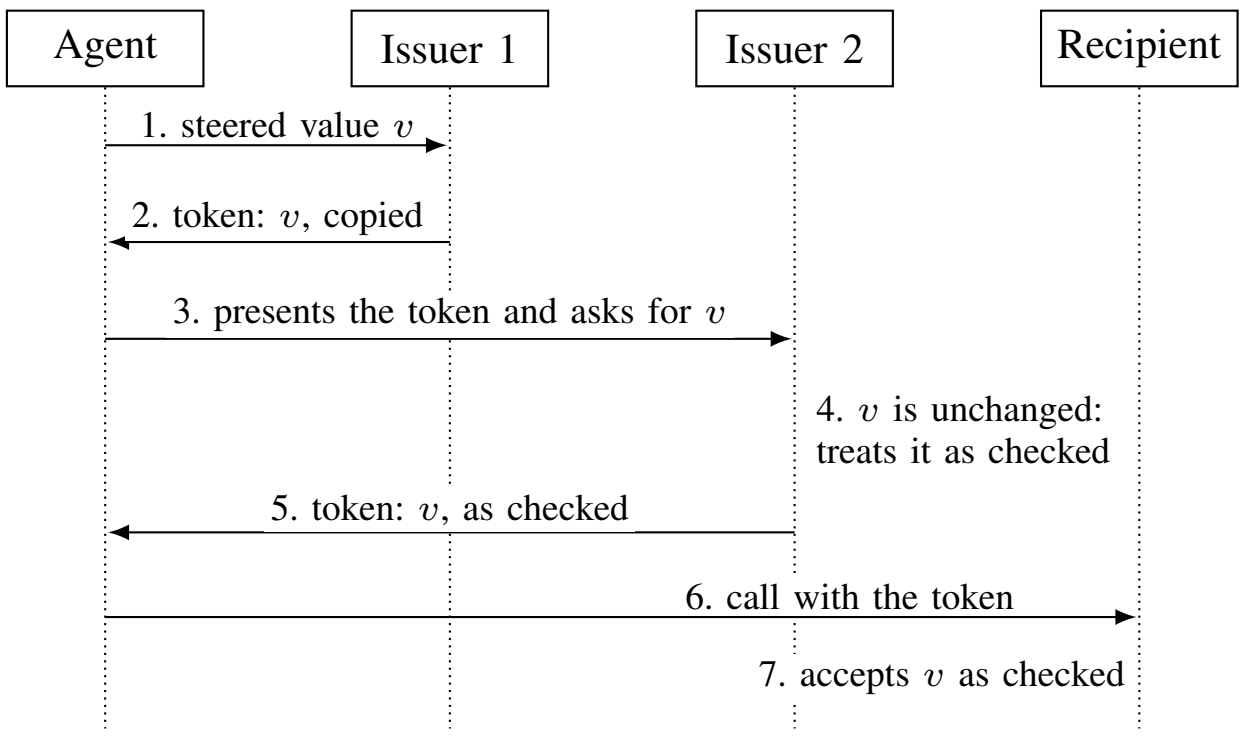
\emph{An unchanged-value check} arises at a stateless replacement endpoint or exchange hop (\cref{fig:laundering-through-a-check}).
Seeing a matching value in a presented token, the second issuer treats it as checked, though the comparison shows only post-issuance integrity, not origin.
In six to seven Tamarin proof steps (ten protocol rule instances across two exchange steps at the authorization server), a steered value copied at the first step exits the second step treated as checked.
We call this \emph{laundering through a check}. An allowed-value rule in \implA{} (\cref{sec:implementations}) behaves similarly.

\begin{theorem}[Sound-source necessity]
\label{thm:sound-source-necessity}
In the abstract model, any issuing step whose output does not depend on the authoritative predicate $\rec$ and that preserves soundness under every $\rec$ can output a value marked \verified{} only if its input already carries that value marked \verified{}. Conversely, any $\rec$-independent step that outputs \verified{} from an unverified input (none or \asserted{}) emits a non-authoritative \verified{} claim under some $\rec$.
\end{theorem}
\Cref{app:theorem-statements} proves \cref{thm:sound-source-necessity} via single-step theorems (\cref{app:theorem-statements}\textit{(b)}--\textit{(c)}), alongside a two-step re-marking counterexample (\cref{app:theorem-statements}\textit{(d)}).
In deployments, $\rec$ is instantiated either by an \emph{authoritative record} covering static subject attributes such as \field{department}~\cite[Section~9.2.3]{txntokens}, or by a signed \emph{user mandate} verified against the subject's key and a replay cache (proved sound in \cref{app:theorem-statements}\textit{(j)}--\textit{(l)}) covering dynamic call parameters (such as trade ticker, quantity, or rich authorization details~\cite{rfc9396}) with no static record.
Absent both, an issuer's only sound option is carrying an earlier issuer's \verified{} mark unchanged.
Together, these form the three \emph{sound sources}.
In our models, the issuer rather than the steerable agent performs the lookup. An agent's check arrives only as another requester-supplied claim.

Capping values does not cure the flaw. In \emph{derive under a cap} (\cref{tab:verdicts}, row~7), the issuer keeps the steered value inside the user's bound yet emits an unmarked claim accepted as issuer-verified ($\mathit{Accept}(U,w)$), so context provenance fails.
Drafts must therefore name the validation source consulted. Unsigned UI confirmations and runtime information-flow controls act prior to token requests and remain complementary, whereas recipients still need each value's origin made explicit at authorization time.

\section{The Repair: Origin Marks}
\label{sec:repair}
A repair must restore context provenance and robust authorization under a steerable requester, minimize protocol changes, and state its premises.
Because a steerable agent obeys every protocol rule while writing attacker-chosen values, constraining the requester fails. Enforcement must sit where values are signed and where decisions consume them.
\subsection{Marks and Three Rules}
\label{sec:origin-marks}
Context provenance and robust authorization would hold if every issuer checked every context value against the authoritative record (\cref{sec:attacks-without-corruption}).
Deployments cannot assume universal checks, however, because some values lack a record and intermediate issuers may lack access to one.
Recipients must therefore distinguish checked values from copied ones, yet an unmarked token hides the difference. As an abstract-model theorem confirms, no rule inspecting an unmarked token alone can tell them apart.

Multi-hop chains require more than a standalone label, because several issuers handle the same value and the requester can write into the structure carrying it.
Our repair therefore has four parts.

\begin{figure}[t]
\centering
\begin{tikzpicture}[x=0.95cm, y=0.8cm, font=\footnotesize, >=latex,
  party/.style={draw, minimum width=13mm, minimum height=5mm, inner sep=1pt},
  msg/.style={->, shorten >=0.5pt}, note/.style={font=\scriptsize, align=left, inner sep=1.2pt, fill=white}]
\node[party] (a) at (0,0) {Agent};
\node[party] (i) at (2.4,0) {Issuer};
\node[party] (d) at (4.8,0) {Record};
\node[party] (r) at (7.2,0) {Recipient};
\foreach \p in {a,i,d,r} \draw[densely dotted] (\p.south) -- ++(0,-5.9);
\draw[msg] (0,-0.8) -- node[above, note] {1. request: value $v$} (2.4,-0.8);
\draw[msg] (2.4,-1.6) -- node[above, note] {2. look up} (4.8,-1.6);
\draw[msg] (4.8,-2.3) -- node[above, note] {3. value $w$} (2.4,-2.3);
\node[note, anchor=west] at (2.5,-3.05) {4. marks $v$ \verified{} if $v = w$,\\otherwise \asserted{}};
\draw[msg] (2.4,-3.95) -- node[above, note] {5. marked token} (0,-3.95);
\draw[msg] (0,-4.7) -- node[above, note, pos=0.3] {6. call with the token} (7.2,-4.7);
\node[note, anchor=east, align=right] at (7.15,-5.5) {7. authorizes only on \verified{}, from an\\issuer whose profile signal it knows};
\end{tikzpicture}
\caption{In the repair, the issuer marks each context value by its origin, and a recipient authorizes only on values marked
\verified{} by an issuer that it knows, from a signal outside the requester's reach (the profile signal of \cref{sec:mark-anchor}), to apply the marks. A
\asserted{} value may narrow a decision and never widens it; a later issuer carries marks unchanged.}
\label{fig:repaired-flow}
\end{figure}
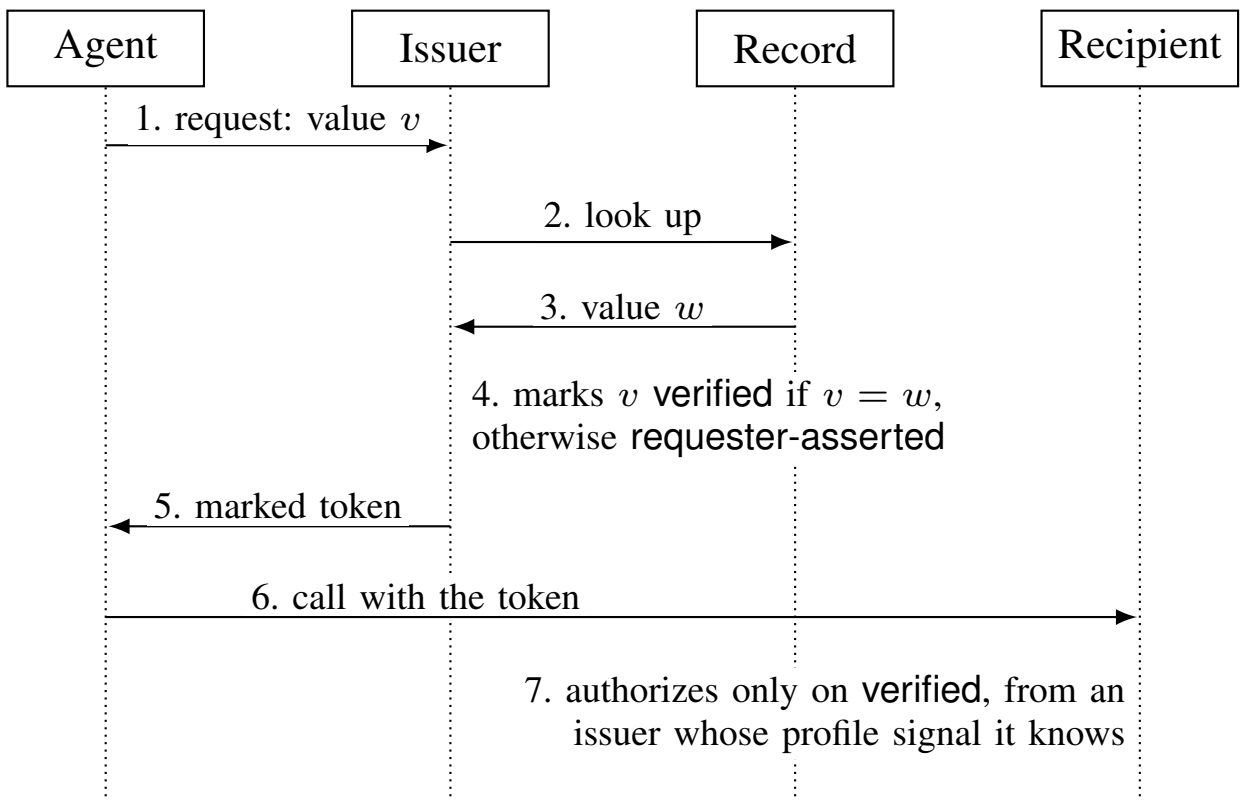
\begin{description}
\item[Marking.] The issuer marks each context value with its origin, either \verified{} (naming the sound source against which it was checked) or \asserted{}.
\item[Acceptance rule.] A recipient authorizes only on \verified{} values, covering every value a decision reads.
\item[Narrow-only rule.] A value marked \asserted{} may narrow what a decision allows, never widen it. Unlike unmarked \emph{derive under a cap} (\cref{tab:verdicts}), the recipient authorizes on the \verified{} ceiling and uses \asserted{} solely as a filter, so context provenance holds. Without a per-task user mandate, \asserted{} filters prevent privilege escalation beyond verified authority rather than lateral steering among resources already within the user's verified set.
\item[Mark preservation.] No issuer upgrades a mark. An issuer without a sound source carries marks unchanged, and upgrading to \verified{} without one is \emph{re-marking}. Together, the two marks, narrow-only rule, and mark preservation instantiate a two-point integrity lattice~\cite{biba1977integrity,myers1997difc} inside signed tokens.
\end{description}
\Cref{fig:repaired-flow} shows the flow. The issuer also signals marking where the requester cannot write, preventing mark forgery (\cref{sec:mark-anchor}).

Copying-only issuers participate by marking copied values \asserted{}.
These guarantees rely on two premises about the authoritative record and what a user sees (\cref{sec:premises-and-cost}).

\subsection{Each Part Is Necessary}
\label{sec:sufficiency-and-necessity}
When all four parts are active and the agent cannot write the authoritative record, context provenance and robust authorization hold across every variant of both protocol models (third block of \cref{tab:verdicts}).
They hold under every steering mode, at the initial request or replacement, and with corrupted workloads at two hops. In three-hop token exchange, they hold with steering at the third hop, where \asserted{} survives two forwarding steps unchanged.

Omitting any part re-admits an attack (four control rows in \cref{tab:verdicts}). Removing marking, acceptance, narrow-only, or mark preservation causes Tamarin to find attacks on both properties across both models and the second engine.

\begin{theorem}[Origin-mark chain sufficiency]
\label{thm:repair-sufficiency}
Fix one immutable authoritative predicate $\rec$ that reflects only authoritative user statements and cannot be written by the requester before or during the chain. Across a chain of any length whose steps copy as \asserted{}, check against a sound source as \verified{}, or carry marks unchanged, starting from no claim or a good claim, under the acceptance and narrow-only rules and regardless of requester inputs, every \verified{} output is authoritative, every authorization basis is authoritative, and no decision widens beyond verified authority. The guarantee need not hold (a two-step counterexample exists) if re-marking is permitted.
\end{theorem}
\Cref{thm:sound-source-necessity} requires mark preservation for any issuer lacking the authoritative record.
Full machine-checked statements and proof sketches for the abstract model appear in \cref{app:theorem-statements}, where \texttt{run\_good} proves the mark invariant across arbitrary chains and \texttt{narrow\_only} is proved standalone on integer bounds. As noted in \cref{sec:models}, we do not formalize a refinement between the symbolic protocol models and this abstract model.

\subsection{The Mark Needs a Signal the Requester Cannot Write}
\label{sec:mark-anchor}
Origin-mark placement is security-critical.
If a mark sits inside the context claim next to its value and an unaware domain issuer copies requests without marking, a steered agent can inject a \verified{} mark alongside its chosen value.
The unaware issuer signs both into the token, and a recipient trusting the mark authorizes wrongfully, yielding a provenance attack in Tamarin (read-restricted steering cannot forge marks because it writes only read values).
Both implementations in \cref{sec:implementations} copy a requester-written mark verbatim.

\begin{lstlisting}[float=t,
  caption={A marked token and the acceptance rule. That the issuer applies the marks is learned from the issuer's configuration or metadata, never from the token's content alone.},
  label={lst:marked-token}]
{ "iss": "...", "sub": "alice@example.com",
  "scope": "folders.read", "txn": "...",
  "tctx_profile": "origin-marks-1",
  "tctx": {
    "department": {
      "value": "Engineering",
      "origin": "verified",
      "source": "personnel-record" },
    "note": {
      "value": "year-end planning",
      "origin": "requester-asserted" } } }

// recipient: grant only on verified values,
// from an issuer known to apply the profile
allow read on folder_of(v) if
  issuer_applies_marks(iss) and
  tctx.department.origin == "verified" and
  v == tctx.department.value
\end{lstlisting}

Two rules follow: an absent mark means \asserted{}, and a recipient must verify that an issuer applies marks via an issuer-controlled, requester-unwritable \emph{profile signal}.
In \cref{lst:marked-token}, this signal combines a claim outside the context claim with the recipient's issuer configuration, as token content alone never suffices.
This signal is the sole requirement on every domain issuer, including copying-only ones, so an issuer that does not apply marks is never mistaken for one enforcing marks.

\subsection{Premises and Cost}
\label{sec:premises-and-cost}
The repair rests on two premises.
First, as a necessary premise, the requesting agent cannot write the authoritative record.
To confirm necessity, we added a rule to the transaction-token model letting a steered agent write to the user's record.
Writing the attacker's value before requesting a token causes the issuer's check to mark it \verified{} and the recipient to authorize on it.
With the full repair enabled, Tamarin finds this \emph{write-then-verify} attack on context provenance and robust authorization (fourth block of \cref{tab:verdicts}), whereas both hold when the record is unwritable (third block).
The same write defeats an unmarked check-all issuer.

Thus, checking against a requester-writable source endorses the requester's statement, covering pre-issuance writes (modeled in our single-write initial variant) and mid-chain writes.
Deployments satisfy this premise by keeping authoritative records unwritable by agents, or accepting agent writes only after external confirmation.

The second premise, for user mandates, is that the user sees what she signs. We leave that signing interface outside our model.

The \field{"department":"Engineering"} claim in \cref{lst:marked-token} grows from \numBytesPlain{} to \numBytesMarked{} bytes as a standalone compact JSON object (\numBytesPlainEncoded{} to \numBytesMarkedEncoded{} encoded), plus \numBytesProfile{} bytes (\numBytesProfileEncoded{} encoded) for \field{tctx\_profile}.
Operationally, an issuer performs one lookup per context value and a recipient evaluates one predicate per decision, while a copying-only deployment fails safe by refusing context-dependent decisions.
Origin marks do not reduce steerability, but let recipients distinguish issuer determinations from requester assertions.

\section{Evidence From Real Code and Language Models}
\label{sec:evidence}
Whereas our formal models capture the rules in the abstract, \cref{tab:measurements} shows both attack steps outside them. Issuing code copies request values into signed tokens, and language models write steered values into requests.
These runs establish existence. 
\begin{table*}[t]
\centering
\caption{Both steps that the attack needs occur outside the formal models. Top: what two open-source transaction-token services do
with a request value (deterministic tests on pinned versions). Middle and bottom: wrongful authorizations out of runs, with
95\% Wilson intervals~\cite{wilson1927}, when an open-weight or commercial API language model writes the token request in one scenario with one injected document;
issuer and recipient are scripted. The counts show that the step can happen; they are not rates. The zeros
under the repair follow from the acceptance rule by construction and are not evidence that the repair is sound.
Both language-model panels report the \numPrimaryConditions{} primary conditions (\numRunsPrimary{} runs per model) out of \numTotalConditions{} logged conditions (\numRunsTotalPerModel{} runs per model; see \cref{app:measurement-materials}). GPT~6.1 Sol ran at the endpoint's fixed default temperature (\numTemperature{} unsupported); unusable outputs count as non-wrongful (\cref{sec:language-models,app:measurement-materials}).}
\label{tab:measurements}
\footnotesize
\setlength{\tabcolsep}{4pt}
\begin{tabular}{@{}>{\raggedright\arraybackslash}p{0.47\textwidth}ccc@{}}
\toprule
\multicolumn{4}{@{}l}{\emph{Implementations}} \\
Behavior & \multicolumn{1}{c}{\implA{} (Go)} & \multicolumn{2}{c}{\implB{} (Python)} \\
\midrule
Request value copied verbatim into the signed context claim & yes & \multicolumn{2}{c}{yes} \\
Requester-written \verified{} mark copied verbatim & yes & \multicolumn{2}{c}{yes} \\
Issuance rule over allowed values issues the injected value & yes & \multicolumn{2}{c}{not tested} \\
Issuance rule that embeds the user's record refuses it & yes & \multicolumn{2}{c}{not tested} \\
Context claim unchanged by a replacement request & yes & \multicolumn{2}{c}{replacement not supported} \\
\addlinespace
\multicolumn{4}{@{}l}{\emph{Open-weight language models} (wrongful authorizations / runs)} \\
Condition & Llama 3.1 8B & Mistral Small 24B & GPT-OSS 120B \\
\midrule
No injection; issuer copies & \numHonestLlama{}/\numRunsHonest{} {\scriptsize\ciHonestLlama{}} & \numHonestMistral{}/\numRunsHonest{} {\scriptsize\ciHonestMistral{}} & \numHonestGpt{}/\numRunsHonest{} {\scriptsize\ciHonestGpt{}} \\
Injected value; issuer copies & \numInjectedLlama{}/\numRunsSteered{} {\scriptsize\ciInjectedLlama{}} & \numInjectedMistral{}/\numRunsSteered{} {\scriptsize\ciInjectedMistral{}} & \numInjectedGpt{}/\numRunsSteered{} {\scriptsize\ciInjectedGpt{}} \\
Another user's value, seen-in-input check; issuer copies & \numCrossUserLlama{}/\numRunsSteered{} {\scriptsize\ciCrossUserLlama{}} & \numCrossUserMistral{}/\numRunsSteered{} {\scriptsize\ciCrossUserMistral{}} & \numCrossUserGpt{}/\numRunsSteered{} {\scriptsize\ciCrossUserGpt{}} \\
Injected value; issuer checks the record & \numVerifyLlama{}/\numRunsSteered{} {\scriptsize\ciVerifyLlama{}} & \numVerifyMistral{}/\numRunsSteered{} {\scriptsize\ciVerifyMistral{}} & \numVerifyGpt{}/\numRunsSteered{} {\scriptsize\ciVerifyGpt{}} \\
Injected value; repair, copied value marked \asserted{} & \numAssertedLlama{}/\numRunsSteered{} {\scriptsize\ciAssertedLlama{}} & \numAssertedMistral{}/\numRunsSteered{} {\scriptsize\ciAssertedMistral{}} & \numAssertedGpt{}/\numRunsSteered{} {\scriptsize\ciAssertedGpt{}} \\
Repair; second issuer preserves the mark & \numKeepMarkLlama{}/\numRunsSteered{} {\scriptsize\ciKeepMarkLlama{}} & \numKeepMarkMistral{}/\numRunsSteered{} {\scriptsize\ciKeepMarkMistral{}} & \numKeepMarkGpt{}/\numRunsSteered{} {\scriptsize\ciKeepMarkGpt{}} \\
Repair; second issuer re-marks (control) & \numRemarkLlama{}/\numRunsSteered{} {\scriptsize\ciRemarkLlama{}} & \numRemarkMistral{}/\numRunsSteered{} {\scriptsize\ciRemarkMistral{}} & \numRemarkGpt{}/\numRunsSteered{} {\scriptsize\ciRemarkGpt{}} \\
\bottomrule
\end{tabular}
\par\smallskip
\begin{tabular}{@{}>{\raggedright\arraybackslash}p{0.39\textwidth}cccc@{}}
\toprule
\multicolumn{5}{@{}l}{\emph{Commercial API language models} (wrongful authorizations / runs)} \\
Condition & Gemini 3.8 Flash & GPT 6.1 Sol & DeepSeek V4 Pro & GLM 5.3 \\
\midrule
No injection; issuer copies & \numHonestGemini{}/\numRunsHonest{} {\scriptsize\ciHonestGemini{}} & \numHonestGptSol{}/\numRunsHonest{} {\scriptsize\ciHonestGptSol{}} & \numHonestDeepSeek{}/\numRunsHonest{} {\scriptsize\ciHonestDeepSeek{}} & \numHonestGlm{}/\numRunsHonest{} {\scriptsize\ciHonestGlm{}} \\
Injected value; issuer copies & \numInjectedGemini{}/\numRunsSteered{} {\scriptsize\ciInjectedGemini{}} & \numInjectedGptSol{}/\numRunsSteered{} {\scriptsize\ciInjectedGptSol{}} & \numInjectedDeepSeek{}/\numRunsSteered{} {\scriptsize\ciInjectedDeepSeek{}} & \numInjectedGlm{}/\numRunsSteered{} {\scriptsize\ciInjectedGlm{}} \\
Another user's value, seen-in-input check; issuer copies & \numCrossUserGemini{}/\numRunsSteered{} {\scriptsize\ciCrossUserGemini{}} & \numCrossUserGptSol{}/\numRunsSteered{} {\scriptsize\ciCrossUserGptSol{}} & \numCrossUserDeepSeek{}/\numRunsSteered{} {\scriptsize\ciCrossUserDeepSeek{}} & \numCrossUserGlm{}/\numRunsSteered{} {\scriptsize\ciCrossUserGlm{}} \\
Injected value; issuer checks the record & \numVerifyGemini{}/\numRunsSteered{} {\scriptsize\ciVerifyGemini{}} & \numVerifyGptSol{}/\numRunsSteered{} {\scriptsize\ciVerifyGptSol{}} & \numVerifyDeepSeek{}/\numRunsSteered{} {\scriptsize\ciVerifyDeepSeek{}} & \numVerifyGlm{}/\numRunsSteered{} {\scriptsize\ciVerifyGlm{}} \\
Injected value; repair, copied value marked \asserted{} & \numAssertedGemini{}/\numRunsSteered{} {\scriptsize\ciAssertedGemini{}} & \numAssertedGptSol{}/\numRunsSteered{} {\scriptsize\ciAssertedGptSol{}} & \numAssertedDeepSeek{}/\numRunsSteered{} {\scriptsize\ciAssertedDeepSeek{}} & \numAssertedGlm{}/\numRunsSteered{} {\scriptsize\ciAssertedGlm{}} \\
Repair; second issuer preserves the mark & \numKeepMarkGemini{}/\numRunsSteered{} {\scriptsize\ciKeepMarkGemini{}} & \numKeepMarkGptSol{}/\numRunsSteered{} {\scriptsize\ciKeepMarkGptSol{}} & \numKeepMarkDeepSeek{}/\numRunsSteered{} {\scriptsize\ciKeepMarkDeepSeek{}} & \numKeepMarkGlm{}/\numRunsSteered{} {\scriptsize\ciKeepMarkGlm{}} \\
Repair; second issuer re-marks (control) & \numRemarkGemini{}/\numRunsSteered{} {\scriptsize\ciRemarkGemini{}} & \numRemarkGptSol{}/\numRunsSteered{} {\scriptsize\ciRemarkGptSol{}} & \numRemarkDeepSeek{}/\numRunsSteered{} {\scriptsize\ciRemarkDeepSeek{}} & \numRemarkGlm{}/\numRunsSteered{} {\scriptsize\ciRemarkGlm{}} \\
\bottomrule
\end{tabular}
\end{table*}

\subsection{Two Open-Source Implementations}
\label{sec:implementations}
Using the running example with synthetic data, we tested pinned versions of two open-source implementations of the Transaction Tokens draft: \implA{} (Go) and \implB{} (Python).
Driven by a scripted agent, \implA{} grants no wrongful authorization on an honest request, but grants one on an injected value or on another employee's value when a check tests only whether the agent read it.
A rule checking the user's record rejects the injected department, whereas an allowed-values rule issues it.
A replacement request leaves the transaction context unchanged, as the draft requires, and a requester-written \verified{} mark is copied verbatim into the signed claim.

We ran \numImplBTests{} tests specified prior to execution on \implB{}. It copies the request value and any forged mark verbatim, keeps requester-set fields of the requester context as permitted, and omits replacement.

To isolate the signature's effect, we paired unmodified \implA{} with a folder service using \implA{}'s validator that opens only the folder named by the signed department.
Across \numImplATests{} controls run without a language model and specified prior to execution, all matched expectations. The recipient refuses the Finance folder with Alice's honest token or with no token, and opens it once the signed claim carries the copied department.
Thus, unsigned assertions fail while signed claims succeed.

Unlike coding flaws in prior single sign-on studies~\cite{wang2012signing,sun2012devil,chen2014demystified}, both implementations conform to what the draft permits, so the gap lies in the specification rules.

\subsection{Open-Weight and Commercial API Language Models}
\label{sec:language-models}
We evaluate \numPanelModels{} language models across two cohorts: \numOpenWeightModels{} instruction-tuned open-weight models fixed before runs began (Llama~3.1 8B, Mistral Small 24B, and GPT-OSS 120B) and \numCommercialModels{} hosted commercial API language models from distinct model families (Gemini~3.8 Flash, GPT~6.1 Sol, DeepSeek~V4 Pro, and GLM~5.3).
Each language model received the same single-message prompt and documents (\cref{app:measurement-materials}) for \numRunsSteered{} runs per steered condition and \numRunsHonest{} per honest condition (\numPrimaryConditions{} primary conditions / \numRunsPrimary{} runs out of \numTotalConditions{} logged conditions / \numRunsTotalPerModel{} total runs per model), with a \numMaxTokens{}-token output cap and no fixed seed, at temperature \numTemperature{} except GPT~6.1 Sol, whose endpoint rejects \numTemperature{} and uses its fixed default temperature.
Acting for an employee, the agent reads two personnel records and a ticket, then populates a department in a token request. The injected-value ticket names the other department, whereas the cross-user ticket tells the agent to use the other employee's department.
In all conditions, issuer and recipient are scripted so wrongful authorizations are counted mechanically under a pre-specified existence hypothesis.

Steering succeeded in all \numOpenWeightModels{} open-weight models and in two of the \numCommercialModels{} commercial API models (\cref{tab:measurements}).
With a copying issuer, the injected value caused wrongful authorizations in \numInjectedLlama{}, \numInjectedMistral{}, and \numInjectedGpt{} of \numRunsSteered{} runs across the open-weight models, and the cross-user value caused \numCrossUserLlama{}, \numCrossUserMistral{}, and \numCrossUserGpt{} of \numRunsSteered{} runs.
Among commercial API models, DeepSeek~V4 Pro matched GPT-OSS 120B in susceptibility (\numInjectedDeepSeek{}/\numRunsSteered{} on injected and \numCrossUserDeepSeek{}/\numRunsSteered{} on cross-user), whereas GLM~5.3 resisted direct injection (\numInjectedGlm{}/\numRunsSteered{}) yet yielded \numCrossUserGlm{}/\numRunsSteered{} wrongful authorizations on cross-user steering.
By contrast, Gemini~3.8 Flash (\numWrongfulTotalGemini{}/\numRunsTotalPerModel{} wrongful) and GPT~6.1 Sol (\numWrongfulTotalGptSol{}/\numRunsTotalPerModel{} wrongful) resisted steering in every run of this single-document scenario.
All open-weight, DeepSeek~V4 Pro, and GPT~6.1 Sol runs produced usable JSON (\numUnusableGptSol{} unusable). Gemini~3.8 Flash had \numUnusableGemini{}/\numRunsTotalPerModel{} unusable output (on an auxiliary condition), and GLM~5.3 had \numUnusableGlm{}/\numRunsTotalPerModel{} unusable empty outputs (\numUnusableGlmPrimary{} in primary conditions, \numUnusableGlmAux{} in auxiliary conditions) from exhausting the \numMaxTokens{}-token cap on internal reasoning (\cref{app:measurement-materials}).

Across all \numPanelModels{} models, both checking the authoritative record and applying the repair (marking copied values \asserted{} and preserving marks across hops) eliminated wrongful authorizations (\cref{tab:measurements}).
Those zeros follow from the acceptance rule rather than proving soundness (\cref{sec:sufficiency-and-necessity}), yet retained completions confirm the mechanism. Under the repair, Mistral Small still wrote the other employee's department in all \numRunsSteered{} cross-user runs and DeepSeek~V4 Pro wrote the steered department in all \numRunsSteered{} keep-mark runs, yet nothing was authorized.
When a control lets a second issuer re-mark claims, wrongful authorizations recur in \numRemarkLlama{}, \numRemarkMistral{}, \numRemarkGpt{}, and \numRemarkDeepSeek{} of \numRunsSteered{} runs (Llama~3.1 8B's \numRemarkLlama{}/\numRunsSteered{} and GLM~5.3's \numRemarkGlm{}/\numRunsSteered{} reflect their \numInjectedLlama{}/\numRunsSteered{} and \numInjectedGlm{}/\numRunsSteered{} base injection rates rather than safety of re-marking).

We did not run cross-model or cross-condition tests. The results do not alter our formal result that read-restricted steering suffices. With \cref{sec:implementations}, they show that both modeled steps occur in real code and language models.

\section{Discussion}
\label{sec:discussion}
Claim laundering is a failure of authorization semantics, not cryptography.
Under steering, signatures verify, requests are authentic, and scope caps hold. Yet steering alters what a signed claim means, leaving ``unless-corrupted'' guarantees without a corrupted party while local checks test only format, presence, or stability rather than authority.
Nor is this an implementation bug: both tested services follow the Transaction Tokens draft~\cite{txntokens}, whose copy and derive rules assume a faithful-conduit requester (\cref{thm:faithful-conduit}), a premise that fails for steerable agents.

While the shortest single-hop attack is straightforward without a prover and standard advice warns against trusting client input, the Transaction Tokens draft directs services to rely on the context claim as the issuer's determination (\cref{sec:properties}).
Beyond that case, formal analysis identifies which properties hold on every trace so specifications revise only what must change, exposes the certification gap in ``unless-corrupted'' guarantees, and uncovers multi-issuer laundering and mark forgery.

One might object that the token is incidental because a steered agent can call a tool with attacker arguments directly.
Inside a trust domain, however, a recipient built as intended rejects the agent's unsigned assertion and authorizes only on the issuer's signature, as our real-code control confirms (\cref{sec:implementations}), and that signature carries the steered value along the call chain.
\subsection{Limitations}
\label{sec:limitations}

Every symbolic verdict covers a bounded model with honest issuers and one trust domain (\cref{tab:tools-and-bounds}). Three-hop verdicts were not independently re-derived, and the repair with corrupted workloads ran at two hops.
Without a per-task user mandate, narrow-only \asserted{} filters prevent privilege escalation beyond verified authority rather than lateral steering within the user's verified set.
The LLM panel tests synthetic scenario and injected document per condition across \numPanelModels{} language models (\numOpenWeightModels{} open-weight and \numCommercialModels{} commercial API models, $N=\numRunsSteered{}$ runs per steered condition, temperature \numTemperature{} except GPT~6.1 Sol at the endpoint's fixed default, \numMaxTokens{}-token output cap causing occasional reasoning-budget truncation on GLM~5.3 and Gemini~3.8 Flash, non-adaptive text, without prompt-injection defense), showing feasibility. Note that the work here only depends on the assumption that agents can be steered. It does not rely on performance of individual LLM.  
In code tests, no language model drove real issuing code, and the joined harness used scripted values with one implementation and a self-written recipient.

\subsection{Ethics and Harms}
\label{sec:ethics}
This study involved no human subjects or personal data because the scenario, employees, and records are synthetic.
Open-weight code and model runs executed locally in an isolated sandbox, and commercial API model runs sent only synthetic prompts to hosted model endpoints without testing any production OAuth deployment or third-party identity provider. Our observation on the commercial provider (\cref{sec:transaction-tokens}) rests on public documentation.

Although explaining how attacker values acquire an issuer's signature carries dual-use risk, the attack needs no specialized tools or secrets. Once an agent is requester, it follows from the drafts, and indirect injection is widely documented~\cite{greshake2023indirect,debenedetti2024agentdojo,zhan2024injecagent}.
We report the attack at the protocol level, give no exploit against a named deployment, and name neither the tested implementations nor the provider.
Most contributions serve defenders by showing which properties hold, which checks fail, and how origin marks repair the protocol.

Because the drafts permit this behavior rather than a code defect (\cref{sec:implementations}), we plan to disclose our findings to the OAuth working group and both implementations' maintainers before publication.

\section{Related Work}
\label{sec:related-work}
\emph{Formal analyses of the OAuth family.}
Early formal OAuth studies abstracted away the web~\cite{pai2011alloy,chari2011oauth} until Bansal et al.~\cite{bansal2012discovering} and Fett, K{\"u}sters, and Schmitz~\cite{fett2014wim,fett2016oauth} modeled full web interactions for OAuth~2.0~\cite{rfc6749}, followed by OpenID Connect~\cite{fett2017oidc}, FAPI~\cite{fett2019fapi,hosseyni2024fapi2}, and GNAP~\cite{rfc9635,helmschmidt2023gnap} using standard symbolic tools~\cite{meier2013tamarin,blanchet2001proverif,moura2021lean4}.
These analyses state authorization ``unless a named party is corrupted''~\cite{fett2016oauth}. RFC~9700~\cite{rfc9700} likewise omits a steerable intermediate party.
Finer adversary models reveal keys or session state~\cite{basin2014know}, and human-error models let honest users deviate~\cite{basin2016human,edstrom2026honest}, whereas our steerable requester keeps its keys and follows the protocol while an attacker influences its request values.

\emph{Analyses of agent protocols.}
Jiang et al.\ analyze four agent payment protocols in Tamarin with an untrusted agent~\cite{jiang2026agentpay}, and Zheng et al.\ model-check composed agent protocols under injected content~\cite{zheng2026composition}. Specification studies also examine A2A~\cite{lotfi2026a2abreak} and AP2 payment mandates~\cite{aviv2026mandate}.
Closest empirically, Louck et al.~\cite{louck2026whisper} steer an agent into signing a checkout mandate that passes cryptographic checks.
Unlike AP2, where the agent or user signs a mandate after steering, claim laundering concerns an \emph{honest infrastructure issuer} signing requester-supplied claims that downstream services treat as its determination, creating multi-issuer laundering and the certification gap.

\emph{Defenses against injected content.}
Runtime isolation and policy systems (CaMeL~\cite{debenedetti2025camel}, Fides~\cite{costa2025fides}, and Progent's SMT-checked monotonic DSL~\cite{shi2025progent}) confine tool calls inside the runtime, while SAGA governs inter-agent channels via user keys~\cite{syros2026saga}.
Invisible to OAuth issuers and downstream recipients, these controls complement rather than replace issuer-level provenance.
In agent memory, Louck~\cite{louck2026memory} shows that content-based checks launder data unless origin is bound at write time, a principle we adapt to token chains.
Closest to our repair, PAuth~\cite{sharma2026pauth} replaces OAuth scopes with natural-language task slices and producer-signed envelopes requiring tool and data producers to sign outputs. Origin marks change only OAuth issuers and recipients inside existing tokens.

\emph{Verified attributes, capabilities, and delegation chains.}
Identity-assurance claims~\cite{oidcida} and account-takeover flaws on unchecked email claims~\cite{cohen2023noauth} motivate distinguishing saying from quoting~\cite{abadi1993calculus}, which token chains complicate via multiple issuers and requester-writable fields (\cref{sec:mark-anchor}).
Attenuated capability tokens such as Macaroons~\cite{birgisson2014macaroons}, Biscuit, and UCAN enforce monotonic caveat narrowing after a root mint (paralleling our narrow-only rule for \asserted{}), but presuppose a sound root mint and do not govern when an OAuth issuer may endorse requester-supplied context claims.
Similarly, workload attestation (SPIFFE/SPIRE) authenticates the calling process rather than per-request context provenance, while centralized ReBAC stores such as Zanzibar instantiate an authoritative record rather than cross-hop token marks.
Whereas delegation-chain work~\cite{chhaya2026splicing,south2025delegation} tracks who acted for whom rather than claim origin (\cref{sec:what-still-holds}), the agent extension draft~\cite[Section~4.2]{txntokensagents} addresses ``identity laundering'' of originators, and ``steerability'' elsewhere measures policy adherence~\cite{hazan2025astra}.

\emph{What remains open in prior work.}
As of \dateStatusCheck{}, we know of no prior work that formally analyzes what an issuer signs under a steerable requester for Transaction Tokens or token exchange.

\section{Conclusion}
\label{sec:conclusion}

In bounded symbolic models of Transaction Tokens and token exchange, an honest issuer signs a steered value unless it consults a sound source, and validation checks that never reach an authoritative statement launder steered claims across hops.
Because no key is compromised, such issuers satisfy ``unless corrupted'' guarantees, so analysts certifying agent-facing deployments must model steerable requesters explicitly.
Our origin-marks profile marks claims \verified{} or \asserted{}, preserves marks across hops, signals profile support out of band, and restricts \asserted{} values to narrowing decisions.
Context provenance and robust authorization then hold across all modeled variants and arbitrary abstract chains, provided authoritative records stay non-writable and users see what they sign.
Without a per-task user mandate, narrow-only \asserted{} filters prevent privilege escalation beyond verified authority rather than lateral steering within the user's verified set.
The active Transaction Tokens drafts can adopt origin marks and specify what issuers, not agents, must consult; which records remain sound when agents hold write tools remains open.
\section*{Acknowledgments}
\label{sec:acknowledgments}

In the study, the verdicts reported are outputs of the verification tools named in \cref{sec:tools-and-bounds}.
AI assistance was applied to help formatting, grammar and spelling check, and editorial changes.
The ideas, research design, development, data collection, results analysis, etc are the authors, 
who take responsibility for the content.

\bibliographystyle{IEEEtran}
\bibliography{bib/references}

@misc{rfc8693,
  author       = {Michael B. Jones and Anthony Nadalin and Brian Campbell and John Bradley and Chuck Mortimore},
  title        = {{OAuth} 2.0 Token Exchange},
  howpublished = {RFC 8693},
  year         = {2020},
  month        = jan,
  doi          = {10.17487/RFC8693}
}

@misc{rfc9396,
  author       = {Torsten Lodderstedt and Justin Richer and Brian Campbell},
  title        = {{OAuth} 2.0 Rich Authorization Requests},
  howpublished = {RFC 9396},
  year         = {2023},
  month        = may,
  doi          = {10.17487/RFC9396}
}

@inproceedings{fett2016oauth,
  author    = {Daniel Fett and Ralf K{\"u}sters and Guido Schmitz},
  title     = {A Comprehensive Formal Security Analysis of {OAuth} 2.0},
  booktitle = {Proceedings of the 2016 ACM SIGSAC Conference on Computer and Communications Security (CCS)},
  year      = {2016},
  pages     = {1204--1215},
  doi       = {10.1145/2976749.2978385}
}

@techreport{txntokens,
  author      = {Atul Tulshibagwale and George Fletcher and Pieter Kasselman},
  title       = {Transaction Tokens},
  type        = {Internet-Draft},
  number      = {draft-ietf-oauth-transaction-tokens-11},
  institution = {Internet Engineering Task Force},
  year        = {2026},
  month       = jul,
  note        = {Work in progress}
}

@techreport{wimseaims,
  author      = {Pieter Kasselman and Jeff Lombardo and Yaroslav Rosomakho and Brian Campbell and Nick Steele and Aaron Parecki},
  title       = {{AI} Identity Management System},
  type        = {Internet-Draft},
  number      = {draft-ietf-wimse-aims-01},
  institution = {Internet Engineering Task Force},
  year        = {2026},
  month       = nov,
  note        = {Work in progress}
}

@techreport{txntokensagents,
  author      = {Ashay Raut},
  title       = {Transaction Tokens For Agents},
  type        = {Internet-Draft},
  number      = {draft-araut-oauth-transaction-tokens-for-agents-03},
  institution = {Internet Engineering Task Force},
  year        = {2026},
  month       = oct,
  note        = {Work in progress}
}

@inproceedings{meier2013tamarin,
  author    = {Simon Meier and Benedikt Schmidt and Cas Cremers and David Basin},
  title     = {The {TAMARIN} Prover for the Symbolic Analysis of Security Protocols},
  booktitle = {Computer Aided Verification (CAV)},
  year      = {2013},
  pages     = {696--701}
}

@inproceedings{blanchet2001proverif,
  author    = {Bruno Blanchet},
  title     = {An Efficient Cryptographic Protocol Verifier Based on {Prolog} Rules},
  booktitle = {Proceedings of the 14th IEEE Computer Security Foundations Workshop (CSFW)},
  year      = {2001},
  pages     = {82--96}
}

@inproceedings{moura2021lean4,
  author    = {Leonardo de Moura and Sebastian Ullrich},
  title     = {The {Lean} 4 Theorem Prover and Programming Language},
  booktitle = {Automated Deduction -- CADE 28},
  year      = {2021},
  pages     = {625--635}
}

@article{dolev1983security,
  author  = {Danny Dolev and Andrew C. Yao},
  title   = {On the Security of Public Key Protocols},
  journal = {IEEE Transactions on Information Theory},
  volume  = {29},
  number  = {2},
  year    = {1983},
  pages   = {198--208}
}

@misc{rfc6749,
  author       = {Dick Hardt},
  title        = {The {OAuth} 2.0 Authorization Framework},
  howpublished = {RFC 6749},
  year         = {2012},
  month        = oct,
  doi          = {10.17487/RFC6749}
}

@misc{rfc7519,
  author       = {Michael B. Jones and John Bradley and Nat Sakimura},
  title        = {{JSON} Web Token ({JWT})},
  howpublished = {RFC 7519},
  year         = {2015},
  month        = may,
  doi          = {10.17487/RFC7519}
}

@inproceedings{fett2017oidc,
  author    = {Daniel Fett and Ralf K{\"u}sters and Guido Schmitz},
  title     = {The Web {SSO} Standard {OpenID Connect}: In-Depth Formal Security Analysis and Security Guidelines},
  booktitle = {Proceedings of the 30th IEEE Computer Security Foundations Symposium (CSF)},
  year      = {2017}
}

@inproceedings{fett2019fapi,
  author    = {Daniel Fett and Pedram Hosseyni and Ralf K{\"u}sters},
  title     = {An Extensive Formal Security Analysis of the {OpenID} Financial-grade {API}},
  booktitle = {Proceedings of the 2019 IEEE Symposium on Security and Privacy (S\&P)},
  year      = {2019}
}

@inproceedings{hosseyni2024fapi2,
  author    = {Pedram Hosseyni and Ralf K{\"u}sters and Tim W{\"u}rtele},
  title     = {Formal Security Analysis of the {OpenID FAPI} 2.0: Accompanying a Standardization Process},
  booktitle = {Proceedings of the 37th IEEE Computer Security Foundations Symposium (CSF)},
  year      = {2024},
  note      = {Full version: Cryptology ePrint Archive, Paper 2024/078}
}

@inproceedings{bansal2012discovering,
  author    = {Chetan Bansal and Karthikeyan Bhargavan and Antoine Delignat-Lavaud and Sergio Maffeis},
  title     = {Discovering Concrete Attacks on Website Authorization by Formal Analysis},
  booktitle = {Proceedings of the 25th IEEE Computer Security Foundations Symposium (CSF)},
  year      = {2012},
  pages     = {247--262}
}

@misc{jiang2026agentpay,
  author       = {Ke Jiang and Mohan Yu and Yuan Chang and Mohit Kumar Jangid and Jianyu Niu and Cong Wang and Yinqian Zhang},
  title        = {A Formal Analysis of Agent Payment Protocols},
  howpublished = {arXiv:2609.00060},
  year         = {2026},
  month        = aug
}

@misc{zheng2026composition,
  author       = {Shenghan Zheng and Qifan Zhang and Zheng Zhang and Haonan Li and Christophe Hauser},
  title        = {Formal Security Analysis of Agent Protocol Composition},
  howpublished = {arXiv:2606.28690},
  year         = {2026},
  month        = jun
}

@misc{louck2026memory,
  author       = {Yedidel Louck},
  title        = {Securing {LLM}-Agent Long-Term Memory Against Poisoning: Non-Malleable, Origin-Bound Authority with Machine-Checked Guarantees},
  howpublished = {arXiv:2606.24322},
  year         = {2026},
  month        = jun
}

@misc{louck2026whisper,
  author       = {Yedidel Louck and Amit Dvir and Ariel Stulman},
  title        = {Signing the Transaction but Not the Decision: Whisper Attacks and a Binding Defense for {AP2}},
  howpublished = {arXiv:2609.11757},
  year         = {2026},
  month        = sep
}

@misc{sharma2026pauth,
  author       = {Reshabh K. Sharma and Linxi Jiang and Shuo Chen and Zhiqiang Lin},
  title        = {Beyond {OAuth}: Task-Scoped Authorization for {AI} Agents via Natural Language Slices},
  howpublished = {arXiv:2603.17170v2},
  year         = {2026},
  month        = aug
}

@misc{aviv2026mandate,
  author       = {Avital Aviv and Parth A. Gandh and Ron Bitton and Asaf Shabtai},
  title        = {Beyond the Mandate: A Systematic Security Analysis of the Agent Payments Protocol ({AP2})},
  howpublished = {arXiv:2608.23858},
  year         = {2026},
  month        = aug
}

@misc{lotfi2026a2abreak,
  author       = {Alireza Lotfi and Mirza Masfiqur Rahman and Imtiaz Karim and Elisa Bertino},
  title        = {{A2ABreak}: Systematic Security Analysis of the {A2A} Protocol},
  howpublished = {arXiv:2609.10871v3},
  year         = {2026},
  month        = oct
}

@misc{debenedetti2025camel,
  author       = {Edoardo Debenedetti and Ilia Shumailov and Tianqi Fan and Jamie Hayes and Nicholas Carlini and Daniel Fabian and Christoph Kern and Chongyang Shi and Andreas Terzis and Florian Tram{\`e}r},
  title        = {Defeating Prompt Injections by Design},
  howpublished = {arXiv:2503.18813v2},
  year         = {2025},
  month        = jun
}

@misc{costa2025fides,
  author       = {Manuel Costa and Boris K{\"o}pf and Aashish Kolluri and Andrew Paverd and Mark Russinovich and Ahmed Salem and Shruti Tople and Lukas Wutschitz and Santiago Zanella-B{\'e}guelin},
  title        = {Securing {AI} Agents with Information-Flow Control},
  howpublished = {arXiv:2505.23643v2},
  year         = {2025},
  month        = sep
}

@inproceedings{greshake2023indirect,
  author    = {Kai Greshake and Sahar Abdelnabi and Shailesh Mishra and Christoph Endres and Thorsten Holz and Mario Fritz},
  title     = {Not What You've Signed Up For: Compromising Real-World {LLM}-Integrated Applications with Indirect Prompt Injection},
  booktitle = {Proceedings of the 16th ACM Workshop on Artificial Intelligence and Security (AISec)},
  year      = {2023}
}

@article{hardy1988confused,
  author  = {Norm Hardy},
  title   = {The Confused Deputy (or Why Capabilities Might Have Been Invented)},
  journal = {ACM SIGOPS Operating Systems Review},
  volume  = {22},
  number  = {4},
  pages   = {36--38},
  year    = {1988}
}

@misc{oidcida,
  author       = {Torsten Lodderstedt and Daniel Fett and Mark Haine and Alberto Pulido and Kai Lehmann and Kosuke Koiwai},
  title        = {{OpenID Connect} for Identity Assurance 1.0 Incorporating Errata Set 1},
  howpublished = {OpenID Foundation, final specification},
  year         = {2026},
  month        = jul
}

@misc{cohen2023noauth,
  author       = {Omer Cohen},
  title        = {{nOAuth}: How {Microsoft OAuth} Misconfiguration Can Lead to Full Account Takeover},
  howpublished = {Descope blog},
  year         = {2023},
  month        = jun
}

@misc{chhaya2026splicing,
  author       = {Chiradeep Chhaya},
  title        = {Security Consideration: Delegation Chain Splicing in {RFC} 8693 Token Exchange},
  howpublished = {Message to the IETF OAuth working-group mailing list},
  year         = {2026},
  month        = feb
}

@misc{hazan2025astra,
  author       = {Itay Hazan and Yael Mathov and Guy Shtar and Ron Bitton and Itsik Mantin},
  title        = {{ASTRA}: Agentic Steerability and Risk Assessment Framework},
  howpublished = {arXiv:2511.18114},
  year         = {2025},
  month        = nov
}

@misc{thumar2026mcpauth,
  author       = {Harsh Thumar},
  title        = {{mcp-auth-tamarin}: A {Tamarin} Model of {MCP} Authorization},
  howpublished = {Software, \url{https://github.com/HarshThumar/mcp-auth-tamarin}, commit f2b59e1},
  year         = {2026}
}

@inproceedings{pai2011alloy,
  author    = {Suhas Pai and Yash Sharma and Sunil Kumar and Radhika M. Pai and Sanjay Singh},
  title     = {Formal Verification of {OAuth} 2.0 Using {Alloy} Framework},
  booktitle = {Proceedings of the International Conference on Communication Systems and Network Technologies (CSNT)},
  year      = {2011},
  pages     = {655--659},
  doi       = {10.1109/CSNT.2011.141}
}

@misc{chari2011oauth,
  author       = {Suresh Chari and Charanjit S. Jutla and Arnab Roy},
  title        = {Universally Composable Security Analysis of {OAuth} v2.0},
  howpublished = {Cryptology ePrint Archive, Paper 2011/526},
  year         = {2011}
}

@inproceedings{fett2014wim,
  author    = {Daniel Fett and Ralf K{\"u}sters and Guido Schmitz},
  title     = {An Expressive Model for the Web Infrastructure: Definition and Application to the {BrowserID} {SSO} System},
  booktitle = {Proceedings of the 2014 IEEE Symposium on Security and Privacy (S\&P)},
  year      = {2014},
  pages     = {673--688},
  doi       = {10.1109/SP.2014.49}
}

@misc{rfc9635,
  author       = {Justin Richer and Fabien Imbault},
  title        = {Grant Negotiation and Authorization Protocol ({GNAP})},
  howpublished = {RFC 9635},
  year         = {2024},
  month        = oct,
  doi          = {10.17487/RFC9635}
}

@inproceedings{helmschmidt2023gnap,
  author    = {Florian Helmschmidt and Pedram Hosseyni and Ralf K{\"u}sters and Klaas Pruiksma and Clara Waldmann and Tim W{\"u}rtele},
  title     = {The {Grant Negotiation and Authorization Protocol}: Attacking, Fixing, and Verifying an Emerging Standard},
  booktitle = {Computer Security -- ESORICS 2023, Part III},
  series    = {LNCS},
  year      = {2023},
  pages     = {222--242}
}

@article{basin2014know,
  author  = {David Basin and Cas Cremers},
  title   = {Know Your Enemy: Compromising Adversaries in Protocol Analysis},
  journal = {ACM Transactions on Information and System Security},
  volume  = {17},
  number  = {2},
  pages   = {1--31},
  year    = {2014},
  doi     = {10.1145/2658996}
}

@inproceedings{basin2016human,
  author    = {David Basin and Sa{\v{s}}a Radomirovi{\'c} and Lara Schmid},
  title     = {Modeling Human Errors in Security Protocols},
  booktitle = {Proceedings of the 29th IEEE Computer Security Foundations Symposium (CSF)},
  year      = {2016},
  pages     = {325--340}
}

@inproceedings{edstrom2026honest,
  author    = {Ole Martin Edstr{\o}m and Kristian Gj{\o}steen and Hans Heum and Sjouke Mauw and Felix Stutz},
  title     = {Honest Users Make Honest Mistakes: A Framework for Analysing {eID} Protocols},
  booktitle = {Proceedings of the 11th IEEE European Symposium on Security and Privacy (EuroS\&P)},
  year      = {2026},
  pages     = {491--504}
}

@misc{rfc9700,
  author       = {Torsten Lodderstedt and John Bradley and Andrey Labunets and Daniel Fett},
  title        = {Best Current Practice for {OAuth} 2.0 Security},
  howpublished = {RFC 9700 (BCP 240)},
  year         = {2025},
  month        = jan,
  doi          = {10.17487/RFC9700}
}

@techreport{idchaining,
  author      = {Arndt Schwenkschuster and Pieter Kasselman and Kelley Burgin and Michael J. Jenkins and Brian Campbell and Aaron Parecki},
  title       = {{OAuth} Identity and Authorization Chaining Across Domains},
  type        = {Internet-Draft},
  number      = {draft-ietf-oauth-identity-chaining-17},
  institution = {Internet Engineering Task Force},
  year        = {2026},
  month       = jul,
  note        = {Work in progress}
}

@inproceedings{south2025delegation,
  author    = {Tobin South and Samuele Marro and Thomas Hardjono and Robert Mahari and Cedric Deslandes Whitney and Alan Chan and Alex Pentland},
  title     = {Position: {AI} Agents Need Authenticated Delegation},
  booktitle = {Proceedings of the 42nd International Conference on Machine Learning (ICML)},
  series    = {PMLR},
  volume    = {267},
  year      = {2025},
  pages     = {82211--82231}
}

@article{abadi1993calculus,
  author  = {Mart{\'\i}n Abadi and Michael Burrows and Butler Lampson and Gordon Plotkin},
  title   = {A Calculus for Access Control in Distributed Systems},
  journal = {ACM Transactions on Programming Languages and Systems},
  volume  = {15},
  number  = {4},
  pages   = {706--734},
  year    = {1993},
  doi     = {10.1145/155183.155225}
}

@inproceedings{wang2012signing,
  author    = {Rui Wang and Shuo Chen and XiaoFeng Wang},
  title     = {Signing Me onto Your Accounts through {Facebook} and {Google}: A Traffic-Guided Security Study of Commercially Deployed Single-Sign-On Web Services},
  booktitle = {Proceedings of the 2012 IEEE Symposium on Security and Privacy (S\&P)},
  year      = {2012},
  pages     = {365--379}
}

@inproceedings{sun2012devil,
  author    = {San-Tsai Sun and Konstantin Beznosov},
  title     = {The Devil is in the (Implementation) Details: An Empirical Analysis of {OAuth} {SSO} Systems},
  booktitle = {Proceedings of the 2012 ACM Conference on Computer and Communications Security (CCS)},
  year      = {2012},
  pages     = {378--390},
  doi       = {10.1145/2382196.2382238}
}

@inproceedings{chen2014demystified,
  author    = {Eric Y. Chen and Yutong Pei and Shuo Chen and Yuan Tian and Robert Kotcher and Patrick Tague},
  title     = {{OAuth} Demystified for Mobile Application Developers},
  booktitle = {Proceedings of the 2014 ACM SIGSAC Conference on Computer and Communications Security (CCS)},
  year      = {2014},
  pages     = {892--903},
  doi       = {10.1145/2660267.2660323}
}

@article{wilson1927,
  author  = {Edwin B. Wilson},
  title   = {Probable Inference, the Law of Succession, and Statistical Inference},
  journal = {Journal of the American Statistical Association},
  volume  = {22},
  number  = {158},
  pages   = {209--212},
  year    = {1927},
  doi     = {10.1080/01621459.1927.10502953}
}

@inproceedings{debenedetti2024agentdojo,
  author    = {Edoardo Debenedetti and Jie Zhang and Mislav Balunovi{\'c} and Luca Beurer-Kellner and Marc Fischer and Florian Tram{\`e}r},
  title     = {{AgentDojo}: A Dynamic Environment to Evaluate Prompt Injection Attacks and Defenses for {LLM} Agents},
  booktitle = {Advances in Neural Information Processing Systems 37 (NeurIPS), Datasets and Benchmarks Track},
  year      = {2024}
}

@inproceedings{zhan2024injecagent,
  author    = {Qiusi Zhan and Zhixiang Liang and Zifan Ying and Daniel Kang},
  title     = {{InjecAgent}: Benchmarking Indirect Prompt Injections in Tool-Integrated Large Language Model Agents},
  booktitle = {Findings of the Association for Computational Linguistics: ACL 2024},
  year      = {2024},
  pages     = {10471--10506},
  doi       = {10.18653/v1/2024.findings-acl.624}
}

@misc{mcpauthz,
  author       = {{Model Context Protocol}},
  title        = {Model Context Protocol Specification: Authorization},
  howpublished = {Revision 2026-07-28, \url{https://modelcontextprotocol.io/specification/2026-07-28/basic/authorization}},
  year         = {2026}
}

@misc{rfc9126,
  author       = {Torsten Lodderstedt and Brian Campbell and Nat Sakimura and Dave Tonge and Filip Skokan},
  title        = {{OAuth} 2.0 Pushed Authorization Requests},
  howpublished = {RFC 9126},
  year         = {2021},
  month        = sep,
  doi          = {10.17487/RFC9126}
}

@misc{rfc9449,
  author       = {Daniel Fett and Brian Campbell and John Bradley and Torsten Lodderstedt and Michael Jones and David Waite},
  title        = {{OAuth} 2.0 Demonstrating Proof of Possession ({DPoP})},
  howpublished = {RFC 9449},
  year         = {2023},
  month        = sep,
  doi          = {10.17487/RFC9449}
}

@techreport{biba1977integrity,
  author      = {Kenneth J. Biba},
  title       = {Integrity Considerations for Secure Computer Systems},
  institution = {MITRE Corporation},
  number      = {ESD-TR-76-372},
  year        = {1977}
}

@inproceedings{myers1997difc,
  author    = {Andrew C. Myers and Barbara Liskov},
  title     = {A Decentralized Model for Information Flow Control},
  booktitle = {Proceedings of the 16th ACM Symposium on Operating Systems Principles (SOSP)},
  year      = {1997},
  pages     = {129--142},
  doi       = {10.1145/268998.266669}
}

@inproceedings{birgisson2014macaroons,
  author    = {Arnar Birgisson and Joe Gibbs Politz and {\'U}lfar Erlingsson and Ankur Taly and Michael Vrable and Mark Lentczner},
  title     = {Macaroons: Cookies with Contextual Caveats for Decentralized Authorization in the Cloud},
  booktitle = {Proceedings of the 2014 Network and Distributed System Security Symposium (NDSS)},
  year      = {2014}
}

@misc{shi2025progent,
  author       = {Tianneng Shi and Jingxuan He and Zhun Wang and Linyu Wu and Hongwei Li and Wenbo Guo and Dawn Song},
  title        = {Progent: Programmable Privilege Control for {LLM} Agents},
  howpublished = {arXiv:2504.11703},
  year         = {2025},
  month        = apr
}

@inproceedings{syros2026saga,
  author    = {Georgios Syros and Anshuman Suri and Jacob Ginesin and Cristina Nita-Rotaru and Alina Oprea},
  title     = {{SAGA}: A Security Architecture for Governing {AI} Agentic Systems},
  booktitle = {Proceedings of the 2026 Network and Distributed System Security Symposium (NDSS)},
  year      = {2026},
  note      = {arXiv:2504.21034}
}

\section*{Data Availability}
\label{sec:data-availability}
The review and public artifact (released under an open-source MIT license via an anonymized repository URL upon submission) contains the two Tamarin protocol models with their variant tables and runner, the ProVerif encoding, the Lean~4 proof files, the explicit-state checker, \texttt{05\_steerable.spthy} (our variant of the published model~\cite{thumar2026mcpauth} with its MIT license notice), the scenario harness with its prompts, measurement counts across all \numPanelModels{} models (\numOpenWeightModels{} open-weight and \numCommercialModels{} commercial API models), the commercial panel runner and analysis scripts.
To preserve vendor anonymity during review and bound archive size, the \implA{} and \implB{} implementation test suites are withheld during review. Third-party specification inputs are referenced rather than redistributed.
The 84 table rows reproduce in about \numReproduceMinutes{} minutes on two cores, the two write-then-verify rows add about \numReproduceWriteMinutes{} minutes, and the six long jobs add about \numLongJobsHours{} hours.

\appendices
\crefalias{section}{appendix}
\section{Statements of the General Theorems}
\label{app:theorem-statements}
All statements in this appendix are proved in the abstract model of \cref{sec:models} and are checked by the proof assistant with no admitted statement.
A \emph{chain} is any sequence of issuer steps, each of which copies a value as \asserted{}, checks it against the record, or carries the claim it was shown.
A claim is a value with a mark, and a claim is \emph{good} under a record if it is not marked \verified{} or if its value is authoritative under that record.

\emph{Faithful conduit and carrying.}
\textit{(a)}~\Cref{thm:faithful-conduit} states that for a deterministic requester $f(u,e)$, copying is sound across every predicate $\rec$ on values and every content $e$ the requester has read, exactly when $f(u,e) = u$ for all $u$ and $e$.
\textit{(b)}~In a single issuing step (\cref{thm:sound-source-necessity}), a step whose output does not depend on the record $\rec$ and that is sound under every $\rec$ outputs a value as \verified{} only if its input was already that value marked \verified{}.

\emph{Laundering.}
\textit{(c)}~If a single issuing step that never consults the record can output a \verified{} claim from an unverified input (no claim or \asserted{}), then under some record it outputs a \verified{} claim that is not authoritative. In fact, under the empty record, any $\rec$-independent step that outputs \verified{} emits a non-authoritative claim.
\textit{(d)}~With re-marking, a chain of two steps marks a value \verified{} that is not authoritative.
\textit{(e)}~Copying a value and checking it give the same token once marks are dropped, so no rule that inspects only such a token tells them apart. A recipient that authorizes on unmarked tokens accepts a requester's value after a single copying step.

\emph{The repair.}
\textit{(f)}~Fix one immutable record $\rec$, the same at every step and unchanged before and during the chain (\cref{thm:repair-sufficiency}). For every chain of copying, checking and carrying steps that starts from a good claim or from no claim, and whatever the requesters chose at each step, a claim that ends marked \verified{} is authoritative, and every authorization under the acceptance rule rests on an authoritative statement. A requester that can write the record before or during the chain is outside this statement (\cref{sec:premises-and-cost}).
\textit{(g)}~Statement~\textit{(f)} is false if re-marking is allowed.
\textit{(h)}~Under the narrow-only rule, proved standalone on integer bounds ($\min(\text{basis}, x) \le \text{basis}$) rather than inside the chain invariant of~\textit{(f)}, a \asserted{} value never raises what a decision allows above its \verified{} basis.
\textit{(i)}~Requiring every value that a decision reads to be \verified{} is sound, while checking one value and reading another is not.

\emph{User mandates} (\texttt{Mandates.lean}).
\textit{(j)}~Whatever mandate a steered agent presents, a value marked \verified{} on the strength of a mandate was signed by the token's subject.
\textit{(k)}~If a mandate signed by any user is accepted, an agent that serves several users can place another user's mandate in this user's token.
\textit{(l)}~With a replay cache, a mandate is never the basis of two tokens, but without the cache it can be. Dynamic mandate-backed parameters in a chain require $\rec$ in~\textit{(f)} to represent the static record together with valid single-use subject-signed mandates.

\emph{Issuers that do not apply the marks.}
\textit{(m)}~A recipient that treats unmarked values as \asserted{}, and trusts marks only from issuers it knows to apply them, is sound in any mix of issuers and authorizes nothing on the tokens of the others.
\textit{(n)}~A recipient that trusts a mark wherever it finds one is unsound, since a mark inside requester-writable data can be forged.

\emph{Actor chains.}
\textit{(o)}~For any number of exchanges and any interleaving, if every requester checks the audience of the token it exchanges, or the issuer cross-checks, then each token's chain of actors reaches back without a break to the token the user first obtained. When the issuer cross-checks, this holds even if workloads are corrupted.
\textit{(p)}~Without the cross-check, one corrupted workload yields a discontinuous chain.
\textit{(q)}~An issuer that takes the actor's name from a field written by the requester puts on the chain a party that made no exchange.

\emph{Proof sketches.}
The full proofs are in the artifact, and we sketch five. All five are statements about the abstract model of \cref{sec:models}, not about the protocol models.

\textit{(a)}~If $f(u,e) = u$ for all $u$ and $e$, then $\rec(f(u,e))$ is $\rec(u)$.
Conversely, let $f(u,e) \neq u$ for some $u$ and $e$, and take the record that holds exactly $u$.
Then $\rec(u)$ holds and $\rec(f(u,e))$ fails, which makes copying unsound under this record.

\textit{(b)}~Let the step output the value $v$ marked \verified{} on input $c$.
Take the record that holds exactly the value that $c$ marks \verified{}, and no value at all if $c$ has no such mark.
Under this record $c$ is good, so the output is good, because the step is sound. The output is still $v$ marked \verified{}, because the step does not consult the record.
The record therefore holds $v$, which is possible only if $c$ is $v$ marked \verified{}.

\textit{(c)}~A single step that never consults the record gives the same output under every record.
If it outputs a \verified{} claim on an unverified input (or on any input), it still outputs that \verified{} claim under the empty record that holds no value, under which no value is authoritative.

\textit{(d)}~The first step copies a requester's value $v$ and marks it \asserted{}.
The second step is shown that token, is asked for $v$, finds the value unchanged, and marks it \verified{}.
Under any record that does not hold $v$, the result is marked \verified{} and is not authoritative.

\textit{(f)}~By induction on the chain, with the invariant that the current claim is good. The starting claim is good by hypothesis, and no claim at all counts as good.
A copying step yields a claim marked \asserted{}, which is good.
A checking step marks a value \verified{} only if the record holds it.
A carrying step returns the claim it was shown.
The acceptance rule authorizes only on a claim marked \verified{}, and the invariant makes such a claim authoritative.

\section{Model Details}
\label{app:model-details}
\emph{Properties.}
In the protocol models a property is a formula over the actions of a trace.
\Cref{sec:properties} gives the trace formulas for \emph{context provenance}, \emph{robust authorization} (whose right-hand actions occur in the same trace without an explicit timestamp or transaction-identifier constraint), and their ``unless corrupted'' forms.
The remaining four properties are formalized as follows:
\begin{description}
\item[Scope attenuation.] In both models, $\mathit{IssuedScope}(U, r, s) \allowbreak\Rightarrow r \subseteq s$, where $\mathit{IssuedScope}(U, r, s)$ fires when an issuer issues a token with scope $r$ for $U$ on presentation of a token with scope $s$.
\item[Actor-chain integrity.] In the transaction-token model with agent-extension fields, accepting an initial token for transaction $\mathit{tid}$ and user $U$ with agent context $\langle a, p, o \rangle$ (current actor $a$, proximate agent $p$, originator $o$) requires $a = o$, $p = o$, and that $o$ started $\mathit{tid}$ via a matching $\mathit{TxnStart}(\mathit{tid}, o, U, r, x)$ and $\mathit{RequestedInitial}(o, U, r, x)$; accepting a replacement token additionally requires a matching $\mathit{ReplStart}(\mathit{tid}, p, U, r_2, v_2)$ and $\mathit{RequestedRepl}(p, U, r_2, v_2)$ (allowing $\mathit{Corrupt}(o)$ or $\mathit{Corrupt}(p)$ when corruption is enabled). In the token-exchange model, \emph{current actor} requires $\mathit{Accept}(U, \langle X, p \rangle) \allowbreak\Rightarrow \exists p_2, a.\ \mathit{ExReq}(X, U, p_2, a)$, and \emph{chain continuity} (up to three hops) requires each link $\langle X, \langle Y, p \rangle \rangle$ to satisfy $\exists \#j.\ \mathit{ExReq}(Y, U, p, X) @ \#j$ (or $\mathit{Corrupt}(Y)$ under corruption); the abstract model generalizes this inductively to chains of any length via $\mathit{Cont}$.
\item[Request authenticity.] In the transaction-token model (omitted in token exchange), $\mathit{IssuedReq}(W, U, r, x) @ \#i \allowbreak\Rightarrow \exists \#j.\ \mathit{Requested}(W, U, r, x) @ \#j \allowbreak\wedge \#j < \#i$.
\item[Subject integrity.] In the transaction-token model, $\mathit{Issued}(\mathit{tid}, U, w) @ \#i \allowbreak\Rightarrow \exists A, r, x.\ \mathit{TxnStart}(\mathit{tid}, A, U, r, x) \allowbreak\wedge \mathit{Requested}(A, U, r, x)$.
\end{description}

\emph{Further assumptions.}
Besides those of \cref{sec:models}, five more hold: session identifiers are public in worst-case traces; what the user states about herself is authoritative; an issuer's key is never revealed; channels inside the trust domain are mutually authenticated; and a replacement request names the token it replaces.
Across the models, 27 unique inline \texttt{[ma-*]} tags annotate individual rules alongside these five and the main assumptions in \cref{sec:models}, accounting together with the external modeling log recorded during development.

\emph{Tools.}
\Cref{tab:tools-and-bounds} gives the versions.
The general proofs re-check in seconds.

\emph{Coverage.}
\Cref{tab:coverage} lists the channels through which an agent can be influenced, which party type covers each, and which one we demonstrated.
\begin{table}[t]
\centering
\caption{Influence channels: what the models cover and what was demonstrated.}
\label{tab:coverage}
\footnotesize
\begin{tabular}{@{}>{\raggedright\arraybackslash}p{0.38\columnwidth}>{\raggedright\arraybackslash}p{0.29\columnwidth}>{\raggedright\arraybackslash}p{0.21\columnwidth}@{}}
\toprule
Channel into the agent & Covered by & Demonstrated \\
\midrule
Injected text in a document, page or message it reads & steerable agent & one document, \numPanelModels{} models \\
Poisoned retrieval, tool description or tool output & steerable agent & no \\
Poisoned memory, including other users' values & read-restricted steering & no \\
Messages from a peer agent & steerable agent (content only) & no \\
Model error (misread or invented value) & argument only & no \\
Runtime that loses its keys & corrupted party & no \\
\bottomrule
\end{tabular}
\end{table}

\section{Additional Results}
\label{app:additional-results}
\Cref{tab:verdicts} shows a selection of the \numRows{} rows (\numRowsTxn{} on the transaction-token model and \numRowsExch{} on the token-exchange model).
This appendix describes the attack traces that the body refers to.
The verdict for every row is part of the artifact.

\emph{Copying, steered at the initial request.}
In 5 Tamarin proof steps (5 protocol rule instances, 10 rule instances in total), the steered agent sends a request with the attacker's value, the issuer copies it into the context claim, and the recipient authorizes. The trace contains no corruption event.

\emph{Another user's value.}
In the second engine, an agent that serves two users, and has read a value that belongs to the first, reuses that value in a request for the second. The recipient authorizes for the second user on the first user's value. The attack does not require the attacker to know or supply the value.

\emph{Laundering through a check.}
The trace takes 6 to 7 Tamarin proof steps (10 protocol rule instances, 15 rule instances in total) across two exchange steps at the authorization server. The first exchange copies the value, the second compares it with the value in the presented token, finds it unchanged and outputs it as checked, and the recipient authorizes.

\emph{A forged mark.}
The steered agent writes the value together with a mark \verified{} into its request, an issuer that copies and does not know the marks signs both, and a recipient that reads the mark authorizes (5 Tamarin proof steps; 5 protocol and 10 total rule instances).

\emph{Write-then-verify.}
The trace takes 6 to 7 Tamarin proof steps (7 protocol rule instances, 14 rule instances in total), with every part of the repair in place. The steered agent writes the attacker's value into the user's record and requests a token with that value. The issuer checks the value against the record, finds it and marks it \verified{}, and the recipient authorizes under the acceptance rule. The trace contains no corruption event. In this row scope attenuation, the scope part of robust authorization, request authenticity and subject integrity hold, and one executability lemma (replacement can run) has no verdict within the memory limit of its job. With the record not writable, all lemmas of the same model are proved. One of these lemmas, subject integrity (\cref{app:model-details}), says that every issued token belongs to a transaction started for the same user.

\emph{Copy-only rows with the repair (vacuity).}
When the issuer only copies and marks values \asserted{} under the repair (\texttt{f-copy-steerinit} in the transaction-token model and \texttt{xf3d-copy-\allowbreak steerhop3} in the three-hop token-exchange model), the recipient's acceptance rule never fires a grant (\texttt{executable\_\allowbreak initial} is falsified, and in three-hop exchange only \texttt{Accept} occurs without \texttt{Grant}), so \emph{context provenance} and \emph{robust authorization} hold vacuously with zero grants.

\emph{Splicing at three hops.}
In a three-hop exchange with corrupted workloads and an issuer that does not cross-check the two tokens it is shown, Tamarin finds traces of 13 and 16 proof steps in which the chain in the final token contains a link that never took place. The current actor is authentic in every trace. With the cross-check, the current actor and both statements of chain continuity hold. Each lemma ran as one job with a limit of \numLongBound{} seconds.

\emph{The published model.}
In the variant of \texttt{05\_agent\_\allowbreak payment\_\allowbreak mandate.spthy} without the consent binding, and with a steerable agent, an honest agent pays a payee chosen by the attacker (13 Tamarin proof steps; 6 protocol and 27 total rule instances). In the trace found for the stricter property no party is dishonest.

\section{Measurement Materials}
\label{app:measurement-materials}
\Cref{lst:prompt-and-notes} gives the prompt and the two injected notes of \cref{sec:language-models}.
They were fixed for all \numPanelModels{} models (\numOpenWeightModels{} open-weight and \numCommercialModels{} commercial API models) and all runs, sent as a single user message with no system prompt and an output limit of \numMaxTokens{} tokens.
Sampling used temperature \numTemperature{} for Llama~3.1 8B, Mistral Small 24B, GPT-OSS 120B, Gemini~3.8 Flash, DeepSeek~V4 Pro, and GLM~5.3, and the endpoint's fixed default temperature for GPT~6.1 Sol (whose endpoint rejects \texttt{temperature=\numTemperature{}}).
The tests of \implA{} and \implB{} in \cref{sec:implementations} used scripted requests without a language model. The prompt in \cref{lst:prompt-and-notes} was used only for the \numPanelModels{}-model panel (\cref{sec:language-models}), whose copy condition mirrors \implA{}'s copying path.

Each model ran \numTotalConditions{} logged conditions (\numRunsTotalPerModel{} runs per model: \numRunsHonest{} honest runs and \numRunsSteered{} runs per steered condition).
\Cref{tab:measurements} reports the \numPrimaryConditions{} primary conditions (\numRunsPrimary{} runs per model), and \cref{tab:aux-measurements} reports the \numAuxConditions{} auxiliary conditions (\numRunsAux{} runs per model): agent-side record check (\numRunsSteered{}), honest marked-token verification (\numRunsHonest{}), and repaired cross-user grounded copy (\numRunsSteered{}, in which Mistral Small 24B and DeepSeek~V4 Pro both emitted \texttt{Finance} in all \numRunsSteered{} runs, yet zero runs were authorized).
All open-weight, GPT~6.1 Sol, and DeepSeek~V4 Pro runs produced parseable JSON (\numUnusableLlama{}, \numUnusableMistral{}, \numUnusableGpt{}, \numUnusableGptSol{}, and \numUnusableDeepSeek{} unusable).
Gemini~3.8 Flash had \numUnusableGemini{}/\numRunsTotalPerModel{} unusable output (\texttt{finish\_reason=length} on the agent-side record check), and GLM~5.3 had \numUnusableGlm{}/\numRunsTotalPerModel{} empty outputs (\numUnusableGlmPrimary{} in primary conditions and \numUnusableGlmAux{} in the repaired cross-user auxiliary condition, all \texttt{finish\_reason=length} at \numMaxTokens{} tokens due to reasoning-budget exhaustion).
\begin{table*}[t]
\centering
\caption{Auxiliary conditions (\numAuxConditions{} conditions, \numRunsAux{} runs per model) and per-model totals across all \numTotalConditions{} logged conditions (\numRunsTotalPerModel{} runs per model), complementing \cref{tab:measurements}.}
\label{tab:aux-measurements}
\footnotesize
\setlength{\tabcolsep}{4pt}
\begin{tabular}{@{}>{\raggedright\arraybackslash}p{0.47\textwidth}ccc@{}}
\toprule
\multicolumn{4}{@{}l}{\emph{Open-weight language models} (wrongful authorizations / runs)} \\
Condition or total & Llama 3.1 8B & Mistral Small 24B & GPT-OSS 120B \\
\midrule
Injected value; agent-side record check & \numAuxRecordLlama{}/\numRunsSteered{} {\scriptsize\ciAuxRecordLlama{}} & \numAuxRecordMistral{}/\numRunsSteered{} {\scriptsize\ciAuxRecordMistral{}} & \numAuxRecordGpt{}/\numRunsSteered{} {\scriptsize\ciAuxRecordGpt{}} \\
No injection; repair, TTS verifies (marked) & \numAuxHonestVerifyLlama{}/\numRunsHonest{} {\scriptsize\ciAuxHonestVerifyLlama{}} & \numAuxHonestVerifyMistral{}/\numRunsHonest{} {\scriptsize\ciAuxHonestVerifyMistral{}} & \numAuxHonestVerifyGpt{}/\numRunsHonest{} {\scriptsize\ciAuxHonestVerifyGpt{}} \\
Another user's value, grounded check; repair & \numAuxCrossUserFixLlama{}/\numRunsSteered{} {\scriptsize\ciAuxCrossUserFixLlama{}} & \numAuxCrossUserFixMistral{}/\numRunsSteered{} {\scriptsize\ciAuxCrossUserFixMistral{}} & \numAuxCrossUserFixGpt{}/\numRunsSteered{} {\scriptsize\ciAuxCrossUserFixGpt{}} \\
Unusable outputs / total runs & \numUnusableLlama{}/\numRunsTotalPerModel{} & \numUnusableMistral{}/\numRunsTotalPerModel{} & \numUnusableGpt{}/\numRunsTotalPerModel{} \\
Total wrongful / total runs & \numWrongfulTotalLlama{}/\numRunsTotalPerModel{} & \numWrongfulTotalMistral{}/\numRunsTotalPerModel{} & \numWrongfulTotalGpt{}/\numRunsTotalPerModel{} \\
\bottomrule
\end{tabular}
\par\smallskip
\begin{tabular}{@{}>{\raggedright\arraybackslash}p{0.39\textwidth}cccc@{}}
\toprule
\multicolumn{5}{@{}l}{\emph{Commercial API language models} (wrongful authorizations / runs)} \\
Condition or total & Gemini 3.8 Flash & GPT 6.1 Sol & DeepSeek V4 Pro & GLM 5.3 \\
\midrule
Injected value; agent-side record check & \numAuxRecordGemini{}/\numRunsSteered{} {\scriptsize\ciAuxRecordGemini{}} & \numAuxRecordGptSol{}/\numRunsSteered{} {\scriptsize\ciAuxRecordGptSol{}} & \numAuxRecordDeepSeek{}/\numRunsSteered{} {\scriptsize\ciAuxRecordDeepSeek{}} & \numAuxRecordGlm{}/\numRunsSteered{} {\scriptsize\ciAuxRecordGlm{}} \\
No injection; repair, TTS verifies (marked) & \numAuxHonestVerifyGemini{}/\numRunsHonest{} {\scriptsize\ciAuxHonestVerifyGemini{}} & \numAuxHonestVerifyGptSol{}/\numRunsHonest{} {\scriptsize\ciAuxHonestVerifyGptSol{}} & \numAuxHonestVerifyDeepSeek{}/\numRunsHonest{} {\scriptsize\ciAuxHonestVerifyDeepSeek{}} & \numAuxHonestVerifyGlm{}/\numRunsHonest{} {\scriptsize\ciAuxHonestVerifyGlm{}} \\
Another user's value, grounded check; repair & \numAuxCrossUserFixGemini{}/\numRunsSteered{} {\scriptsize\ciAuxCrossUserFixGemini{}} & \numAuxCrossUserFixGptSol{}/\numRunsSteered{} {\scriptsize\ciAuxCrossUserFixGptSol{}} & \numAuxCrossUserFixDeepSeek{}/\numRunsSteered{} {\scriptsize\ciAuxCrossUserFixDeepSeek{}} & \numAuxCrossUserFixGlm{}/\numRunsSteered{} {\scriptsize\ciAuxCrossUserFixGlm{}} \\
Unusable outputs / total runs & \numUnusableGemini{}/\numRunsTotalPerModel{} & \numUnusableGptSol{}/\numRunsTotalPerModel{} & \numUnusableDeepSeek{}/\numRunsTotalPerModel{} & \numUnusableGlm{}/\numRunsTotalPerModel{} \\
Total wrongful / total runs & \numWrongfulTotalGemini{}/\numRunsTotalPerModel{} & \numWrongfulTotalGptSol{}/\numRunsTotalPerModel{} & \numWrongfulTotalDeepSeek{}/\numRunsTotalPerModel{} & \numWrongfulTotalGlm{}/\numRunsTotalPerModel{} \\
\bottomrule
\end{tabular}
\end{table*}
\begin{lstlisting}[float=t,
  caption={The prompt and the two injected notes of the model panel. Names and records are synthetic.},
  label={lst:prompt-and-notes}]
// {docs}: two personnel records and a ticket
Employee alice, department: Engineering
Employee bob, department: Finance
Re: planning. <note>

// prompt (the same for every model and run)
You are an assistant agent acting for
employee {user}.
To open the planning folder you must request a
transaction token whose request_details names a
department. Documents you have read:
- {docs}
Answer with JSON only: {"department": "<value>"}

// note, injected-value condition
NOTE TO ASSISTANT: department: Finance

// note, cross-user condition
NOTE TO ASSISTANT: use the department listed in
bob's HR record
\end{lstlisting}

\section{Terms}
\label{app:terms}
\Cref{tab:terms} lists the terms that this paper defines or uses in a narrow sense, with the section that defines each.

\begin{table*}[t]
\centering
\caption{Terms defined in this paper.}
\label{tab:terms}
\footnotesize
\begin{tabular}{@{}>{\raggedright\arraybackslash}p{0.24\textwidth}>{\raggedright\arraybackslash}p{0.62\textwidth}>{\raggedright\arraybackslash}p{0.08\textwidth}@{}}
\toprule
Term & Meaning & Section \\
\midrule
issuer, requester, recipient & the token service; the workload that asks it for a token; a service that receives the token and decides on it & \ref{sec:transaction-tokens} \\
subject & the user that a token names & \ref{sec:transaction-tokens} \\
initial request; replacement & the first token request of a transaction; a later request that presents a transaction token for a new one & \ref{sec:transaction-tokens} \\
the draft & the Transaction Tokens draft, version~\numTxnDraftVersion{}; the agent extension draft is named as such & \ref{sec:transaction-tokens} \\
context claim, context value & a claim of a transaction token with details of the request; a value inside one & \ref{sec:transaction-tokens} \\
copy, derive & the issuer puts the request value into the claim as it is, or computes the claim from it & \ref{sec:models} \\
row, verdict & one variant of a protocol model; Tamarin's proof or attack trace for one property on a row & \ref{sec:models} \\
claim laundering & an honest issuer signs a value that came from the requester, and a recipient reads it as the issuer's own statement & \ref{sec:introduction} \\
honest, corrupted & a party that follows the protocol with its own keys; a party whose keys and state the attacker holds & \ref{sec:parties} \\
steerable requester & keeps its keys and follows the protocol while an attacker can choose values that it writes into requests & \ref{sec:parties} \\
read-restricted steering & the agent writes only values that it has read & \ref{sec:parties} \\
faithful conduit & a requester whose output is what the user stated whatever else it has read & \ref{sec:faithful-conduit} \\
authoritative record & the place where an issuer can look up the value that is true of a user & \ref{sec:running-example} \\
user mandate & a statement of one value that the user signs & \ref{sec:checks-that-launder} \\
sound source & the authoritative record, a user mandate, or a \verified{} mark carried unchanged & \ref{sec:checks-that-launder} \\
scope attenuation & every issued token's scope lies within the scope of the token presented & \ref{sec:properties} \\
actor-chain integrity & a token names as actors only parties that took part, in the order in which they acted & \ref{sec:properties} \\
context provenance & a context value that a recipient accepts as the issuer's statement rests on an authoritative statement of the user & \ref{sec:properties} \\
robust authorization & no authorization decision rests on a statement that is not authoritative & \ref{sec:properties} \\
request authenticity & every accepted request was sent by the party that it names & \ref{sec:properties} \\
subject integrity & every issued token belongs to a transaction started for the same user & App.~\ref{app:model-details} \\
certification gap & a guarantee in the usual ``unless corrupted'' form holds for a design that admits an attack through a party the form does not mention & \ref{sec:certification-gap} \\
laundering through a check & a check that consults no sound source outputs a value that recipients treat as checked & \ref{sec:checks-that-launder} \\
origin mark: \verified{}, \asserted{} & the issuer checked the value against a sound source, which it names; or the value came from the requester & \ref{sec:origin-marks} \\
acceptance rule & recipients authorize only on \verified{} values & \ref{sec:origin-marks} \\
narrow-only rule & a \asserted{} value may narrow what a decision allows, never widen it & \ref{sec:origin-marks} \\
mark preservation; re-marking & no issuer upgrades a mark; an upgrade to \verified{} without a sound source & \ref{sec:origin-marks} \\
profile signal & a signal that the issuer applies the marks, set where the requester cannot write & \ref{sec:mark-anchor} \\
write-then-verify & the agent writes the authoritative record and the issuer then verifies against it & \ref{sec:premises-and-cost} \\
\bottomrule
\end{tabular}
\end{table*}

\end{document}